\documentclass[journal]{IEEEtran}
\IEEEoverridecommandlockouts
\usepackage{cite}
\usepackage{amsmath,amssymb,amsfonts}
\usepackage{algorithmic}
\usepackage{graphicx}
\usepackage{textcomp}
\usepackage{xcolor}
\def\BibTeX{{\rm B\kern-.05em{\sc i\kern-.025em b}\kern-.08em
    T\kern-.1667em\lower.7ex\hbox{E}\kern-.125emX}}

\usepackage{makecell}
\usepackage{tabularx, booktabs}
\newcolumntype{Y}{>{\centering\arraybackslash}X}
\usepackage{subcaption}
\usepackage{tikz} 
\usetikzlibrary{calc, arrows.meta, intersections, backgrounds, fit, positioning, shapes.misc, fadings, through,decorations.pathreplacing, shapes,arrows,shapes.multipart, shapes.geometric}
\usetikzlibrary {patterns,patterns.meta} 
\usepgflibrary{patterns.meta} 
\usepackage{multirow}
\usepackage{tabularx}
\usepackage{pgfplots, pgfplotstable} 
\usepackage{bm}

\tikzset{
decision/.style = {diamond, draw, fill=blue!20, font = \scriptsize,
  text width=2.5em, text centered, node distance=3cm, inner sep=0pt},
decision2/.style = {diamond, draw, aspect = 2, fill=blue!20, font = \scriptsize,
  text width=2.5em, text centered, node distance=3cm, inner xsep=1pt}, 
block/.style = {rectangle, draw, fill=blue!20, 
  text width=4em, 
  font = \scriptsize,
  text centered, 
  rounded corners, minimum height=3em, execute at begin node={\hyphenpenalty=10000\exhyphenpenalty=10000\relax}}, 
blocknor/.style = {rectangle, draw, fill=blue!20, 
  text width=4em, 
  font = \scriptsize,
  text centered, 
  minimum height=3em, execute at begin node={\hyphenpenalty=10000\exhyphenpenalty=10000\relax}}, 
octagon/.style = {shape=regular polygon, regular polygon sides=8, font = \scriptsize, draw, inner sep = 0pt, text centered, execute at begin node={\hyphenpenalty=10000\exhyphenpenalty=10000\relax}},
line/.style = {draw, -latex'},
biline/.style = {draw, latex'-latex'},
cloud/.style = {draw, ellipse,fill=red!20, node distance=3cm,
  minimum height=2em},
subroutine/.style = {draw,rectangle split, rectangle split horizontal,
  rectangle split parts=3,minimum height=1cm,
  rectangle split part fill={red!50, green!50, blue!20, yellow!50}},
mycircle/.style = {draw, circle, fill=blue!20, text centered, font = \scriptsize, execute at begin node={\hyphenpenalty=10000\exhyphenpenalty=10000\relax}},
connector/.style = {draw,circle,node distance=3cm,fill=yellow!20},
data/.style = {draw, trapezium,node distance=3cm,fill=olive!20},
picturebox/.style={draw,rounded corners,minimum width=3.32cm,minimum height=2 cm,align=center},  
FIT/.style = {draw, fill=gray!30,
                 inner xsep=4mm, inner ysep=3mm,
                 fit=#1},        
closeFIT/.style = {draw, 
                 inner xsep=1mm, inner ysep=1mm,
                 fit=#1},
dashFIT/.style = {draw, dashed, 
                 inner xsep= 2mm, inner ysep=1mm,
                 fit=#1},
closeFITnoline/.style = {inner xsep=1mm, inner ysep=1mm,
                 fit=#1},
person/.style={trapezium, draw, trapezium stretches=true, trapezium left angle=75, trapezium right angle=75, 
    align=center, inner sep = 2pt, font = \scriptsize, text centered, execute at begin node={\hyphenpenalty=10000\exhyphenpenalty=10000\relax}},
person2/.style={
    chamfered rectangle,
    draw,
    chamfered rectangle xsep=3mm,
    chamfered rectangle ysep=1mm,
    align=center,
    inner sep=1pt,
    font=\scriptsize,
    text centered,
    execute at begin node={\hyphenpenalty=10000\exhyphenpenalty=10000\relax}
}
}

\pgfplotsset{compat=1.18} 

\begin{document}

\title{\textsc{RESynth}: Reverse Engineering Netlists for Logic Synthesis Tool Identification\\
}

\author{Kevin Xu, \IEEEmembership{Student Member, IEEE}, Maxwell Guo, Majd Almudhry, Justin Park, and Samuel Pagliarini, \IEEEmembership{Member, IEEE} \\
\thanks{This research is funded by the National Science Foundation Graduate Research Fellowship Program, under grant number DGE2140739, and by the CMU ECE Ann and Martin McGuinn Graduate Fellowship, to the first author. This work was also funded by CMU's Critical Technology Initiative (CTI). \\ \hspace*{1em} The authors are with the Department of Electrical and Computer Engineering, Carnegie Mellon University, Pittsburgh, PA, USA (e-mail: kx2@cmu.edu; mwguo@andrew.cmu.edu; malmudhr@andrew.cmu.edu; jjpark2@andrew.cmu.edu; pagliarini@cmu.edu).}

}

\maketitle

\begin{abstract}

Unauthorized usage or theft of proprietary synthesis tool software is a major security concern for electronic design automation (EDA) companies and export control enforcers. EDA vendors currently depend on a variety of licensing techniques to defend their software, but these techniques do not account for the scenario where the software has already been compromised and employed to illegally fabricate chips. To address this problem, this paper presents \textsc{RESynth}, a machine learning (ML)-based logical reverse engineering (RE) solution that identifies the synthesis tool used to generate a gate-level netlist and provides forensic evidence to support investigations into such misuse. The solution integrates hyperdimensional computing (HDC) and a graph neural network (GNN). The HDC technique utilizes path, ring, and star encodings, along with a novel bidirectional encoding. For training and evaluation, we curate a database of 99 register-transfer level (RTL) designs synthesized using one open-source and two commercial synthesis tools. \textsc{RESynth} achieves up to 96.4\% and 98.2\% classification accuracy for the GNN and HDC models, respectively, and successfully distinguishes the open-source tool from the commercial synthesis tools. Among the four HDC encoding schemes, the proposed bidirectional encoding provides the highest classification accuracy. Experimental results verify the effectiveness of \textsc{RESynth} in the RE of chip design software, and establish synthesis-tool provenance analysis as a new research direction. We also open source the design database and source code to facilitate future research.

\end{abstract}

\begin{IEEEkeywords}
Reverse engineering, hardware security, logic synthesis, machine learning, graph neural networks, hyperdimensional computing
\end{IEEEkeywords} 

\section{Introduction}

Silicon foundries, intellectual property (IP) providers, and fabless design houses form a highly interconnected ecosystem in the modern, globalized semiconductor supply chain. The distributed nature of this ecosystem poses pronounced security challenges. Thus, protecting semiconductor technologies has become a strategic priority. Through recent initiatives, including the CHIPS and Science Act~\cite{chipsact2022, facts2022}, the U.S. government has invested heavily in strengthening the domestic IC manufacturing industry, reversing the trend of offshoring that persisted for decades. Since 2019, U.S. export control policies have increasingly restricted certain countries' access to advanced fabrication technologies, including cutting-edge lithography equipment from ASML~\cite{asml2019, ASML2023ExportControl}.

However, advanced fabrication equipment alone is insufficient for designing modern integrated circuits. Chip designers also require specialized electronic design automation (EDA) software that is technology-compatible with advanced fabrication capabilities. Synthesis tools translate high-level Register Transfer Level (RTL) code into gate-level netlists through a series of transformations that optimize for power, performance, and area (PPA). They represent decades of research and development and are produced by only a handful of prominent vendors. Having access to a state-of-the-art synthesis tool is indispensable for designing competitive computer chips; therefore, synthesis tools have become a \emph{de facto} logistical bottleneck in the chip design flow.

Recently, the U.S. Department of Commerce informed major EDA vendors that certain chip design software requires licenses for export, re-export, or transfer to foreign countries~\cite{USrestrictsEDA}. The severity of the penalties imposed for export-control violations underscores the importance of these technologies --  for example, in 2025, a major EDA vendor agreed to pay a \$140 million penalty for unauthorized exports of EDA software to restricted entities~\cite{gov2025cadencefines}. This case shows that access to and distribution of chip design software are matters of significant concern for both industry and government agencies. 

In practice, however, there is no straightforward way to enforce the aforementioned restrictions. Unlike fabrication equipment, which has large physical dimensions and can be tracked throughout the supply chain, software has no physical form. As a result, tracing the distribution and use of software cannot rely on conventional customs or border inspections. Instead, commercial EDA vendors rely on software licensing, cloud-based deployment, hardware-locked licenses, and related methods to protect their software. Nevertheless, these measures are mainly preventative in nature. Once a gate-level netlist has been generated using an unauthorized synthesis tool (and the resulting chips have been fabricated), such measures provide no direct forensic evidence of which synthesis tool produced it. To meet this challenge, we propose \textsc{RESynth}, a machine learning (ML)-based framework that performs logical reverse engineering (RE) of gate-level netlists to infer the synthesis tool used to generate them.

Existing logical RE techniques focus on extracting high-level circuit components and subcircuits from gate-level netlists. These techniques employ circuit graph analysis and ML-based solutions, to name a few prominent approaches. However, \textsc{RESynth} addresses a different logical RE task -- no prior work has applied logical RE to synthesis tool identification~\cite{xu2026survey}.

Specifically, our work makes the following contributions:
\begin{itemize} 
    \item We curate and open source a large database of pre-synthesized circuits generated using two commercial synthesis tools, under varying parameters, such as `old' and `new' tool versions, as well as different target clock frequencies, available at~\cite{anonrepo}.
    
    \item We develop and open-source a netlist blinding tool for pre-processing, as well as a graph neural network (GNN) method, and four hyperdimensional computing (HDC) methods for classifying the synthesis tool from a gate-level netlist~\cite{anonrepo}.
    \item We validate the proposed framework by including an open-source synthesis tool in both classification experiments and a dimensionality reduction visualization.
   
\end{itemize}

\section{Background}

To properly position our work, we refer to two \emph{forms} of reverse engineering: physical RE and logical RE. In physical RE, a gate-level netlist of an IC is obtained by decapping, delayering, and imaging the chip~\cite{torrance2009state}. In logical RE, structural and functional analyses of a gate-level netlist are conducted to identify high-level components, such as arithmetic modules, finite state machines (FSMs), and multi-bit registers~\cite{azriel2021survey}. Malicious logical RE can facilitate IP theft of a given IC, allowing the production of counterfeit chips. On the other hand, benign logical RE can be used to verify IP piracy by comparing a fabricated/suspected chip against the original design~\cite{yasaei2021gnn4ip}. Logical RE can also aid in the detection of tampering during the fabrication process. Importantly, in this work, we only perform \textbf{benign logical RE}, as explained in the threat model provided below. 

\subsection{Threat Model}

\newcommand{\blockwidth}{5em}
\newcommand{\blockheight}{3.5em}
\newcommand{\initcolor}{red!20}
\newcommand{\initedgecolor}{red}
\newcommand{\flowhorizontaldist}{0.75cm}
\newcommand{\flowverticaldist}{0.3cm} 
\newcommand{\gnncolor}{magenta!20}
\newcommand{\gnnedgecolor}{purple}
\newcommand{\starcolor}{green!20}
\newcommand{\staredgecolor}{green}
\newcommand{\bidircolor}{cyan!20}
\newcommand{\bidiredgecolor}{cyan}
\newcommand{\horizdist}{0.3cm}
\newcommand{\tallvert}{0.7cm}

\newcommand{\octsize}{2.5em}

\newcommand{\defcolor}{green!20}
\newcommand{\advcolor}{red!20}

In our threat model, we assume the adversary is a nation-state or company with restricted access to commercial synthesis tools. The first attack scenario is theft of the software itself, which would allow the adversary to produce computer chips with advanced features and competitive PPA. Assuming adversaries also have access to a silicon foundry, they could then establish an independent IC supply chain and fabricate chips at will\footnote{Technically, other entities would still be required, i.e., testing and packaging vendors.}. The second attack scenario is that the adversaries develop their own synthesis tool after stealing optimization strategies or unique techniques from leading commercial synthesis tools. The consequences are identical to those of the first attack scenario, but the possibility of an adversary using a newly developed synthesis tool makes it necessary for our framework to be able to identify non-commercial synthesis tools as well.

\begin{figure}
    \centering
    \begin{tikzpicture} [node distance = 2.5 cm, auto]         
        \node[blocknor, fill = \defcolor, minimum height = \blockheight-1em, text width = \blockwidth-2.5em] (obfus) {Netlist database};
        \node (dataicon) [inner sep = 0pt, above left = -0.25cm and -0.2cm of obfus] {\includegraphics[height=0.7cm]{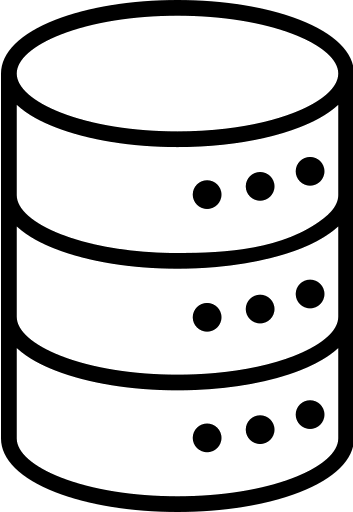}};
        
        \node[text width = \blockwidth-1em, right = \horizdist of obfus] (star) {};
        \node[block, fill = \defcolor, minimum height = \blockheight-2.5em, text width = \blockwidth-0.5em, above = \flowverticaldist - 0.3cm of star] (gnn) {GNN method};
        \node[block, fill = \defcolor, minimum height = \blockheight-2.5em, text width = \blockwidth-0.5em, below = \flowverticaldist - 0.3cm of star] (hdc) {HDC methods};

        \node[blocknor, fill = \defcolor, minimum height = \blockheight-1em, text width = \blockwidth-2em, right = \horizdist of star] (finmodels) {\textsc{RESynth} Trained models}; 
        \node (aicon) [inner sep = 0pt, above left = -0.1cm and -0.39cm of finmodels] {\includegraphics[height=0.6cm]{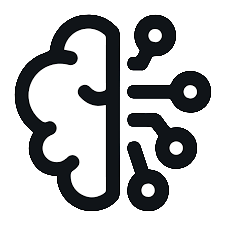}};

        \node[block, fill = \defcolor, minimum height = \blockheight-1em, text width = \blockwidth-2em, below = \flowverticaldist+0.75cm of finmodels] (resynth) {Deploy \textsc{RESynth}};
        \node[blocknor, fill = \defcolor, minimum height = \blockheight-1.1em, text width = \blockwidth-3em, left = \horizdist of resynth] (blind) {Blind netlist};
        \node (netlisticon) [inner sep = 0pt, above left = -0.05cm and -0.35cm of blind, fill=white] {\includegraphics[height=0.4cm]{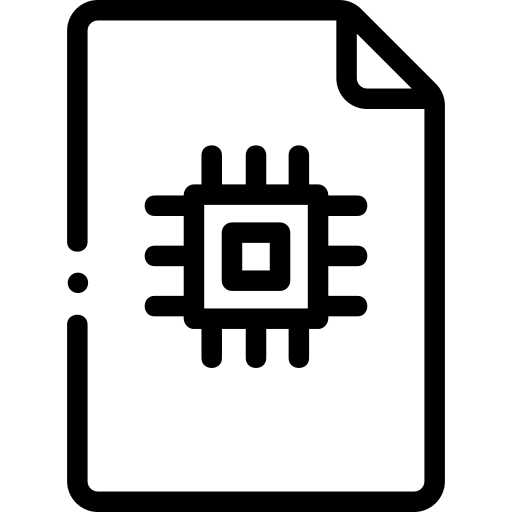}};
                
        \node[person, fill = \defcolor, minimum height = \blockheight-1.5em, text width = \blockwidth-0.7em, above left = -0.25cm and \horizdist+0.6cm of blind] (govt) {Export control enforcer};
        \node[person, fill = \defcolor, minimum height = \blockheight-1.5em, text width = \blockwidth-0.7em, below left = -0.25cm and \horizdist+0.6cm of blind] (company) {Synthesis tool vendor};
        \node (shield) [inner sep = 0pt, above left = -0.3cm and 0.3cm of govt] {\includegraphics[height=0.5cm]{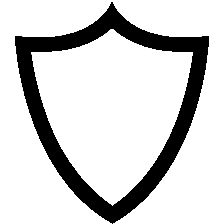}};
        \node (shield2) [inner sep = 0pt, above left = -0.3cm and 0.3cm of company] {\includegraphics[height=0.5cm]{icons/shield.png}};

        \node[block, fill = \defcolor, minimum height = \blockheight-2em, text width = \blockwidth, above right = -0.35cm and \horizdist of resynth, inner sep = 1.6pt] (infert) {Infer commercial synthesis tool};
        \node[block, fill = \defcolor, minimum height = \blockheight-2em, text width = \blockwidth, below right = -0.35cm and \horizdist of resynth, inner sep = 1.6pt] (detectu) {Detect new synthesis tool};
        \node[block, fill = \defcolor, minimum height = \blockheight-1em, text width = \blockwidth-2em, below right = -0.35cm and \horizdist of infert] (final) {\textbf{Evidence acquired}};
        \node (checkmark) [inner sep = 0pt, above left = -0.2cm and -0.35cm of final] {\includegraphics[height=0.5cm]{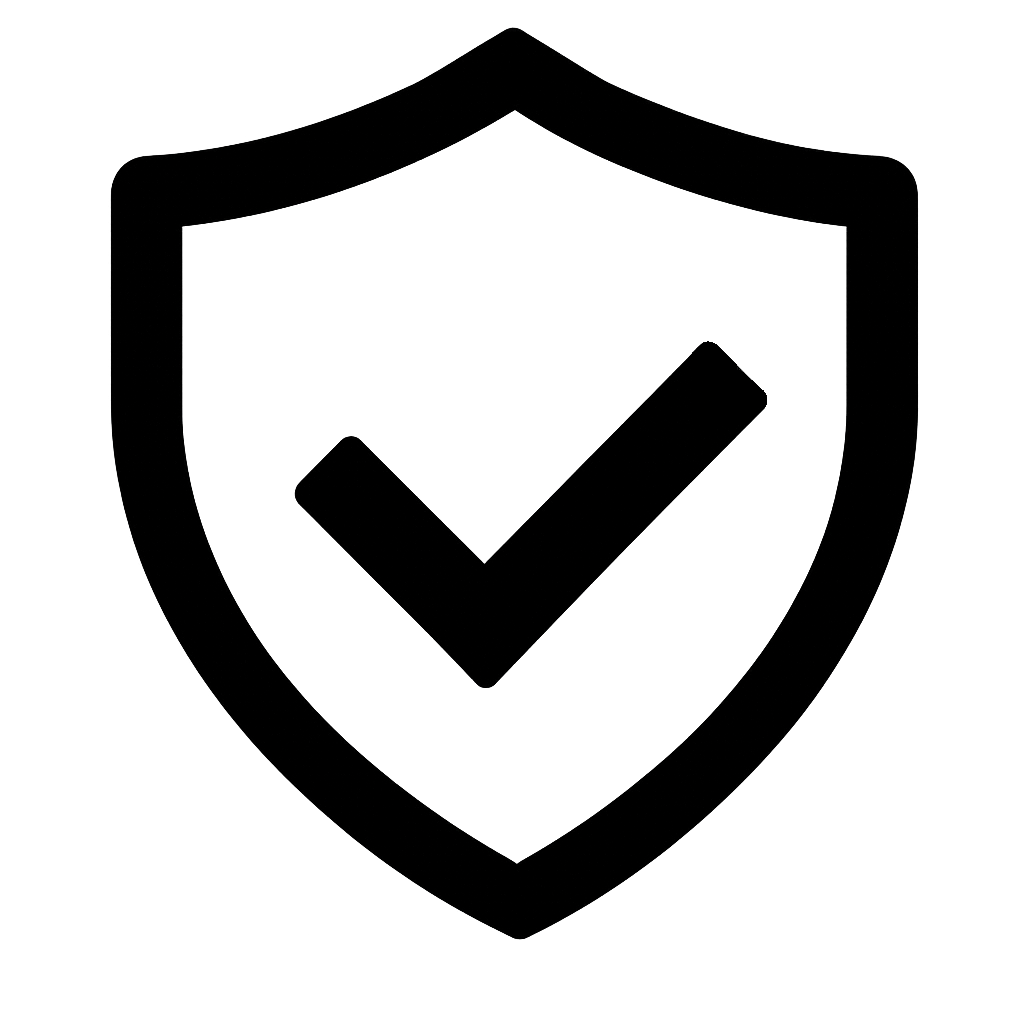}};
        
        \node[blocknor, fill = \advcolor, minimum height = \blockheight-1em, text width = \blockwidth-2em, below = \flowverticaldist+0.9cm of blind] (advchip) {Fabricated chip};
        \node (advic) [inner sep = 0pt, above left = -0.13cm and -0.45cm of advchip] {\includegraphics[height=0.60cm]{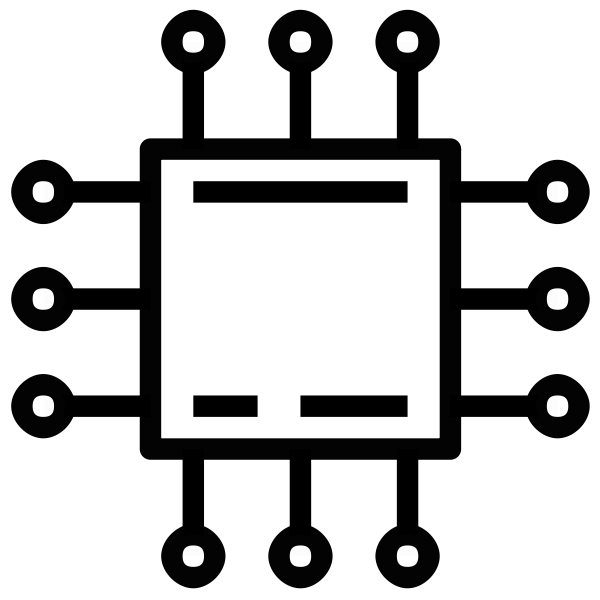}};
        
        \node[block, fill = \advcolor, minimum height = \blockheight-1.5em, text width = \blockwidth-1em, above right = -0.35cm and \horizdist of advchip] (steal) {Steal IP of synthesis tool};
        \node[block, fill = \advcolor, minimum height = \blockheight-1.5em, text width = \blockwidth-1em, below right = -0.35cm and \horizdist of advchip] (replicate) {Replicate synthesis tool};
        \node[person2, fill = \advcolor, minimum height = \blockheight-1.5em, text width = \blockwidth-0.9em, below right = -0.12cm and \horizdist of steal] (adv) {Rival nation or company};

        \node (pirate2) [inner sep = 0pt, above left = 0cm and -1.6cm of adv] {\includegraphics[height=0.5cm]{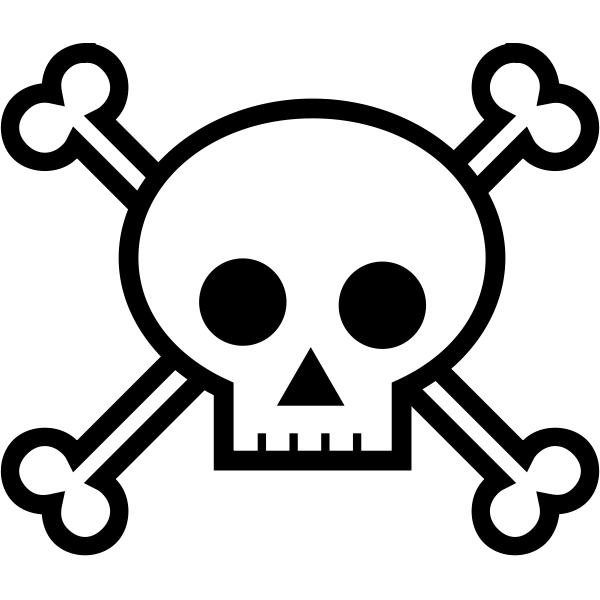}};

        \path[line] (obfus) -- (gnn.west);
        \path[line] (obfus) -- (hdc.west);
        \path[line] (gnn.east) -- (finmodels);
        \path[line] (hdc.east) -- (finmodels);

        \path[line] (finmodels) -- (resynth);
        \path[line] (blind) -- (resynth);
        \path[line] (govt.east) -- (blind);
        \path[line] (company.east) -- (blind);

        \path[line] (resynth) -- (infert.west);
        \path[line] (resynth) -- (detectu.west);
        \path[line] (infert.east) -- (final);
        \path[line] (detectu.east) -- (final);

        \path[line] (advchip) -- (blind);
        \path[line] (steal.west) -- (advchip);
        \path[line] (replicate.west) -- (advchip);
        \path[line] (adv) -- (steal.east);
        \path[line] (adv) -- (replicate.east);

        \scoped[on background layer]
        \node[fill = white] (back) [dashFIT = (obfus) (gnn) (star) (hdc) (finmodels)] {}; 
            
        \scoped[on background layer]
        \node[fill = white] (back2) [dashFIT = (govt) (company) (resynth) (infert) (detectu) (final) ] {};

        \scoped[on background layer]
        \node[fill = white] (back3) [dashFIT = (advchip) (steal) (replicate) (adv)] {};

        %
          
    \end{tikzpicture}
    \caption{Threat model diagram, showing the training phase of \textsc{RESynth} (top), the defender's application of \textsc{RESynth} to obtain forensic evidence of past theft or misuse of synthesis tools (middle), and the adversary's acts (bottom).}
    \label{fig:pipeline}
    \vspace{-1em}
\end{figure}

According to these attack scenarios, we consider two types of defenders who can use \textsc{RESynth}: (i) an enforcement entity (e.g., a government agency) whose objective is to ensure compliance with export controls, and (ii) EDA companies themselves, which have a vested interest in protecting their proprietary software to remain competitive. Notably, both defenders can train the ML models used by \textsc{RESynth} without fabricating a single chip. A defender may obtain the adversary's fabricated chips, perform physical RE to recover a gate-level netlist, and apply \textsc{RESynth} to infer the synthesis tool from the recovered netlist. It is assumed that the defender knows the company that designed the original IC and whether that company is authorized to use the identified synthesis tool. The defender can then determine whether or not a commercial synthesis tool was employed. This information can serve as evidence in investigations of synthesis tool replication or IP theft. Fig.~\ref{fig:pipeline} summarizes the entire threat model.

It is important to note that \textsc{RESynth} is not intended to directly prevent theft or unauthorized use of synthesis tools, nor is it an IP obfuscation scheme. Instead, it serves as a \textbf{forensic tool} that provides evidence regarding which synthesis tool was used to generate a given netlist.

\subsection{Related Work}

Early logical RE techniques are mainly algorithmic in nature and employ user-defined heuristics. They focus on identifying numerous types of chip design elements, including datapath words~\cite{li2013wordrev, tashjian2015control}, registers~\cite{meade2016relic, brunner2019fastrelic}, FSMs~\cite{mcelvain2001methods, shi2010efficient, meade2016refsm}, partial RTL functions~\cite{portillo2019rertl, sisco2023loop}, and subcircuit modules~\cite{li2012behavioral, soeken2015simulation, subramanyan2014structfunct}. In particular, these techniques emphasize examining the fan-in cone of a gate or wire to characterize its function and its surrounding contextual information in the netlist~\cite{shi2010efficient, li2013wordrev, tashjian2015control, subramanyan2014structfunct, meade2016relic}. Furthermore, with the significant advancements in ML in recent years, ML-based methods for logical RE have attracted growing interest. Initially, convolutional neural networks (CNNs) were commonly employed. The method in~\cite{dai2017deep} transformed netlists into Boolean matrices for CNN inference, and the method in~\cite{fayyazi2019deep} improved upon the previous approach by using a sparse mapping algorithm and level-dependent decaying sum existence vectors.

In 2021, Hong~\emph{et al.} introduced one of the first techniques based on a graph neural network (GNN)~\cite{hong2021circuit}. The technique converts a netlist to an undirected graph, where each gate (graph node) is featurized using a one-hot encoding of its gate type, setting a standard for subsequent GNN-based methods. Then, graph convolution layers aggregate the node features and construct high-dimensional embeddings that represent the entire netlist. In the same year, Alrahis~\emph{et al.} developed GNN-RE, which combines one-hot encoded gate type features with additional gate properties (such as the functions of neighboring gates or fan-in and fan-out degrees) to form a feature vector for each node. GNN-RE can classify  at the gate level, labeling each graph node with a subcircuit type.

Another method, ABGNN (Asynchronous Bidirectional Graph Neural Network)~\cite{he2021arithmetic}, transforms the netlist into a directed acyclic graph and trains two separate GNNs, which aggregate node features in two opposite directions (from input to output and vice versa); the resulting embeddings are then concatenated to form the feature vector for each graph node. These earlier techniques inspired a wave of GNN-based logical RE works~\cite{chowdhury2021reIGNN, wang2022functionality, bucher2022appgnn, chowdhury2023converts, wu2023gamora, li2025dagnnre}. In summary, the GNN's inherent ability to learn graph structural relationships enables it to effectively capture the neighborhood information of gates in the netlist.

HDC is applied to logical RE in~\cite{genssler2024HDCircuit}. After converting a netlist into an undirected graph, the method performs a fixed-limit depth first search (DFS) at every gate to capture its neighborhood information. A sequence of hypervector operations merges the neighborhood information into a single hypervector for each netlist, allowing the classification of the netlist's overall functionality. CircuitHD, a follow-up work, evaluates three types of hypervector encoding, referred to as ``path,'' ``ring,'' and ``star'' encoding~\cite{genssler2024CircuitHD}. HDC approaches offer several advantages over GNNs. For instance, encoding and training in HDC models can be performed in a single iteration (one-shot), whereas GNN models typically require multiple training epochs to refine their parameters~\cite{genssler2024CircuitHD}. 

All the reported logical RE techniques have focused on reverse engineering specific circuit components from the gate-level netlist. According to the literature review in~\cite{xu2026survey}, no prior technique has sought to RE the synthesis tool that generated the netlist. While our work is inspired by seminal techniques such as~\cite{he2021arithmetic} and~\cite{genssler2024CircuitHD}, we introduce a \textbf{novel HDC encoding method} and an \textbf{alternative GNN model} for a completely different RE problem. 

Despite being distinct from earlier logical RE works in the hardware security domain, synthesis tool RE shares \emph{some} similarities with research problems in software security: namely, compiler provenance, entropy checking, and binary identification. Early compiler provenance techniques relied on assembly instruction idioms and structural patterns in control flow graphs (CFGs) to identify the compiler that produced a binary, along with its version and optimization settings~\cite{rosenblum2010compiler, rosenblum2011compiler}. More recent techniques leverage deep learning methods. For instance,~\cite{benoit2021binary} applies a GNN architecture, and~\cite{he2022binprov} implements a transformer-based embedding model.

Entropy-based works analyze the byte-level randomness of executable sections to identify compression, encryption, and packing, with broader applications in malware detection~\cite{lyda2007entropy, sorokin2011entropy}. Furthermore, binary similarity detection techniques identify shared program logic across different builds, typically through analysis of their CFGs. For example, BinDiff uses structural graph-based matching, and Gemini deploys deep neural network graph embeddings~\cite{dullien2004bindiff, xu2017gemini}.

These software security problems also share methodological parallels with logical RE. We will show that the GNN component of \textsc{RESynth} uses deep learning to map the circuit graphs of input netlists to synthesis tool characteristics, which is comparable to the usage of deep learning methods in software security to embed the CFGs of binaries. However, the instruction set architecture and CFG-dependent features used in software security do not readily translate to any IC components. Conversely, the impact of technology mapping and timing optimization on netlist structures has no direct counterpart in compiled programs. It is therefore necessary to use a specialized hardware-aware solution for logic synthesis tool provenance. \textsc{RESynth} is the first solution to address this unique RE problem. Our methods for \textsc{RESynth} are described in detail in the following section.

\section{Methods}

Our main research contributions consist of a GNN-based method and four HDC-based methods for netlist classification with respect to the synthesis tools used to generate them. To support the training of our classifiers, we first construct a database containing a host of RTL designs and then generate their corresponding netlists to serve as training and testing data. We also develop a netlist blinding tool to eliminate synthesis tool-specific gate names from the netlists as part of a preprocessing pipeline. In addition, we use a support vector machine (SVM) model as a baseline classifier to evaluate the effectiveness of the proposed GNN- and HDC-based methods.

\subsection{Database Preparation}
\newcommand{\designNum}{99}
\newcommand{\netlistNum}{948}

We collect {\designNum} RTL designs from a variety of benchmark sources, including OpenCores~\cite{opencores}, FreeCores (a fork of OpenCores)~\cite{freecores}, ISCAS89~\cite{iscas89}, Efabless~\cite{efabless}, and multiple standalone open source designs. Although {\designNum} samples are considered a relatively small collection by modern ML standards, they form a significant dataset size for logical RE. A prior review found that the majority of logical RE techniques evaluate their performance on at most a few dozen distinct netlists; the field is constrained by the paucity of standardized, open-source chip designs~\cite{xu2026survey}. 

As such, the \textsc{RESynth} benchmarks constitute one of the largest datasets reported to date in logical RE. In addition, these designs were curated to ensure that their syntax and coding templates are accepted by various synthesis tools. This entailed extensive revisions to many of the RTL designs, including the removal of FPGA elements and non-synthesizable Verilog constructs, the correction of compilation and syntax errors, and code modifications to ensure the compatibility of the designs with all five types of synthesis tools in this study. Hence, the assembly of the \textsc{RESynth} database, and the pre-processing and synthesis of its designs, represent substantial contributions in their own right.

We synthesize the designs with two leading commercial tools and an open-source tool, labeled as ``Tool A,'' ``Tool B,'' and ``Tool C,'' respectively. We refrain from providing the tool names as the vendor agreements are restrictive and forbid any notion of ``benchmarking.'' The ASAP7 standard cell library is initially used in all cases~\cite{asap7}. 

For commercial tools, each design is synthesized using an ``old'' and a ``new'' version. Specifically, the ``old'' setting corresponds to the 2014 and 2009 versions of Tools A and B, respectively, and the ``new'' setting signifies their 2024/2025 versions. For the open-source tool, only the most recent version (``new'') is used. Furthermore, all designs are synthesized using either a ``fast'' or ``slow'' setting, which refers to the clock speed. A ``fast'' target clock period is set to 1 $ns$, while a ``slow'' clock period is set to 1,000 $ns$, corresponding to frequencies of 1 GHz and 1 MHz, respectively. Considering all combinations of these settings, each RTL design produces up to ten netlists, with four netlists from each commercial tool and two netlists from the open-source tool (where only the clock speed varies). Lastly, we develop a script to generate statistics for all synthesized netlists, including the number of gates, flip-flops (FFs), and circuit area. Across the dataset, the average gate count is 21,500; the average FF count is 4,647; and the average area is 51,394.31 $\mu m^2$. The largest netlist contains 797,924 gates. More details about the database are available in~\cite{anonrepo}.

\subsection{Netlist Blinding Tool}

After logic synthesis, variable names from the RTL design may be preserved in the form of gate or net names. Therefore, RTL components, such as control signals or registers, could remain identifiable in the netlist. However, when a gate-level netlist is extracted from a physical IC, gate and net names become arbitrary strings without any high-level semantic meaning. To emulate these ``physical RE effects,'' we develop a netlist blinding tool to remove semantic meaning from gate and net names. Another motivation for blinding is that synthesis tools follow consistent naming conventions; one could otherwise forego complex analysis and identify a tool simply by examining the prefixes and suffixes of instance/net names and recording the patterns in their syntax. 

On a first pass through a gate-level netlist, the blinding tool extracts all instance and net names from the netlist and stores them with their associated blinded names (``gate'' or ``net,'' followed by a sequence of numbers) in a dictionary data structure. On a second pass through the netlist, the tool applies the Aho-Corasick~\cite{ahocorasick1975} text search and replacement algorithm to search for all dictionary keys in the netlist and replace them with their blinded counterparts. Our blinding tool is a heavily modified version of the open-source ``fsed'' utility~\cite{fsed}.

\subsection{Support Vector Machine Baseline} 

A baseline ML experiment was conducted to establish a performance reference for the proposed methods and to assess the overall difficulty of the research problem. Inspired by a seminal netlist analysis study that utilizes ML to detect hardware Trojans within gate-level netlists~\cite{hasegawa2016trojan}, we implement an SVM model, with a radial basis function kernel. The model takes as input a feature vector that records the number of gates of each type in the netlist. A 5-fold cross validation experiment is performed for evaluation. Unfortunately, the model's classification performance is near-random (average $F_1$ score is 57.4\%, see Section~\ref{sec:results} for more details). The result suggests that gate-type counts alone provide insufficient information for synthesis tool identification. More complex ML models, such as deep learning or HDC, are needed to capture not only gate type features, but also gate connectivity and netlist structural properties.

\vspace{-1em}

\subsection{Graph Neural Network}

\newcommand{\smallcirclesize}{0.75cm}
\newcommand{\smallercirclesize}{0.35cm}
\newcommand{\tinycirclesize}{0.2cm}
\newcommand{\smallrectsize}{0.25cm}
\newcommand{\tinyvertdist}{0.2cm}
\newcommand{\tinyhorizdist}{0.1cm}
\newcommand{\smallgraphdist}{0.75cm}
\newcommand{\layervertoffset}{0.815cm}
\def\s{0.2} 
\tikzstyle{parallelogram}=[trapezium, draw, minimum width= 2cm, minimum height = 0.8cm, trapezium stretches=true, trapezium left angle=105, trapezium right angle=75]
\begin{figure}
    \centering

    \begin{tikzpicture} [node distance = 2.5 cm, auto] 
        \node (normalcircuit) [draw, rounded corners] {\includegraphics[height=1.25cm]{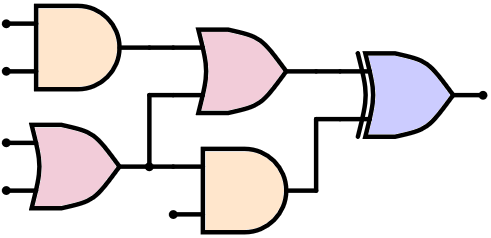}};

        \node[mycircle, fill = orange!20, minimum size = \smallercirclesize, below left = 0.25cm and -0.43cm of normalcircuit] (star_gate1) {};
        \node[mycircle, fill = purple!20, minimum size = \smallercirclesize, right = \flowhorizontaldist of star_gate1] (star_gate2) {};
        \node[mycircle, fill = blue!20, minimum size = \smallercirclesize, right = \flowhorizontaldist of star_gate2] (star_gate3) {};
        \node[mycircle, fill = purple!20, minimum size = \smallercirclesize, below = \flowverticaldist of star_gate1] (star_gate4) {};
        \node[mycircle, fill = orange!20, minimum size = \smallercirclesize, below = \flowverticaldist of star_gate2] (star_gate5) {};

        \path[biline] (star_gate1) -- (star_gate2); 
        \path[biline] (star_gate2) -- (star_gate3); 
        \path[biline] (star_gate4) -- (star_gate2); 
        \path[biline] (star_gate4) -- (star_gate5); 
        \path[biline] (star_gate5) -- (star_gate3); 

        \node[block, fill = white, minimum height = \blockheight-1.5em, text width = \blockwidth, below left = -1.2cm and \flowhorizontaldist*2 of normalcircuit] (gnetlist) {Gate-level netlist}; 
        \node[block, fill = white, minimum height = \blockheight, text width = \blockwidth, below = \flowverticaldist of gnetlist] (ugraph) {Undirected graph representation}; 
        \node[block, fill = white, minimum height = \blockheight, text width = \blockwidth, below = \flowverticaldist of ugraph] (embeddings) {Featurize to node embeddings}; 
        \node[block, fill = white, minimum height = \blockheight, text width = \blockwidth, below = \flowverticaldist of embeddings] (traingnn) {Train with neural network layers}; 
        \node[block, fill = white, minimum height = \blockheight-1.5em, text width = \blockwidth, below = \flowverticaldist of traingnn] (predict) {Predict synthesis tool};  
        \node[below right = 0.05cm and -1cm of embeddings] (colmidpoint) {}; 

        \node[mycircle, fill = purple!30, minimum size = \tinycirclesize, inner sep = 0pt, right = 1.5cm of colmidpoint] (sg1_2) {};
        \node[mycircle, fill = orange!30, minimum size = \tinycirclesize, inner sep = 0pt, below = \tinyvertdist of sg1_2] (sg1_1) {};
        \node[mycircle, fill = blue!30, minimum size = \tinycirclesize, inner sep = 0pt, above = \tinyvertdist of sg1_2] (sg1_3) {};
        \node[mycircle, fill = purple!30, minimum size = \tinycirclesize, inner sep = 0pt, above right = 0cm and \tinyhorizdist of sg1_1] (sg1_4) {};
        \node[mycircle, fill = orange!30, minimum size = \tinycirclesize, inner sep = 0pt, above right = 0cm and \tinyhorizdist of sg1_2] (sg1_5) {};
        \draw (sg1_1) -- (sg1_2); 
        \draw (sg1_2) -- (sg1_3); 
        \draw (sg1_4) -- (sg1_2); 
        \draw (sg1_4) -- (sg1_5); 
        \draw (sg1_5) -- (sg1_3); 

        \node[parallelogram, rotate = 90, below right = 0.25cm and 1.3cm of colmidpoint] (layer1) {};

        \node[mycircle, fill = red!30, minimum size = \tinycirclesize, inner sep = 0pt, right = \smallgraphdist of sg1_2] (sg2_2) {};
        \node[mycircle, fill = yellow!90, minimum size = \tinycirclesize, inner sep = 0pt, below = \tinyvertdist of sg2_2] (sg2_1) {};
        \node[mycircle, fill = cyan!50, minimum size = \tinycirclesize, inner sep = 0pt, above = \tinyvertdist of sg2_2] (sg2_3) {};
        \node[mycircle, fill = red!30, minimum size = \tinycirclesize, inner sep = 0pt, above right = 0cm and \tinyhorizdist of sg2_1] (sg2_4) {};
        \node[mycircle, fill = yellow!90, minimum size = \tinycirclesize, inner sep = 0pt, above right = 0cm and \tinyhorizdist of sg2_2] (sg2_5) {};
        \draw (sg2_1) -- (sg2_2); 
        \draw (sg2_2) -- (sg2_3);
        \draw (sg2_4) -- (sg2_2); 
        \draw (sg2_4) -- (sg2_5);
        \draw (sg2_5) -- (sg2_3); 

        \node[parallelogram, rotate = 90, below right = \layervertoffset and 0.16cm of layer1] (layer2) {};


        \node[parallelogram, draw = white, rotate = 90, below right = \layervertoffset and 0.16cm of layer2] (layer3) {};
        \definecolor{squarecolor}{RGB}{0, 120, 20}
        \newcommand{\recty}{0.0cm}
        \begin{scope}[shift={(layer3.west)}, xshift=-0.1cm, yshift = \recty]     
            \fill[squarecolor] (0,0*\s) rectangle (\s,1*\s);
            \fill[squarecolor] (0,1*\s) rectangle (\s,2*\s);
            \fill[squarecolor] (0,2*\s) rectangle (\s,3*\s);
            \fill[squarecolor] (0,3*\s) rectangle (\s,4*\s);
            \fill[squarecolor] (0,4*\s) rectangle (\s,5*\s);
            \fill[squarecolor] (0,5*\s) rectangle (\s,6*\s);
            \fill[squarecolor] (0,6*\s) rectangle (\s,7*\s);
            \fill[squarecolor] (0,7*\s) rectangle (\s,8*\s);
        
            \draw (0,0) rectangle (\s,8*\s);
            \foreach \y in {1,2,3,4,5,6,7} {
                \draw (0,\y*\s) -- (\s,\y*\s);
            }
        \end{scope}


        \node[parallelogram, draw = white, rotate = 90, below right = \layervertoffset and 0.16cm of layer3] (layer4) {};
        
        \begin{scope}[shift={(layer4.west)}, xshift=-0.1cm, yshift = \recty]
            \fill[squarecolor] (0,0*\s) rectangle (\s,1*\s);
            \fill[squarecolor!20] (0,1*\s) rectangle (\s,2*\s);
            \fill[squarecolor] (0,2*\s) rectangle (\s,3*\s);
            \fill[squarecolor!20] (0,3*\s) rectangle (\s,4*\s);
            \fill[squarecolor] (0,4*\s) rectangle (\s,5*\s);
            \fill[squarecolor] (0,5*\s) rectangle (\s,6*\s);
            \fill[squarecolor] (0,6*\s) rectangle (\s,7*\s);
            \fill[squarecolor!10] (0,7*\s) rectangle (\s,8*\s);
        
            \draw (0,0) rectangle (\s,8*\s);
            \foreach \y in {1,2,3,4,5,6,7} {
                \draw (0,\y*\s) -- (\s,\y*\s);
            }
        \end{scope}


        \node[parallelogram, draw = white, rotate = 90, below right = \layervertoffset and 0.16cm of layer4] (layer5) {};

        \definecolor{squarecolortwo}{RGB}{71, 196, 160} 
        \begin{scope}[shift={(layer5.west)}, xshift=-0.1cm, yshift = \recty]     
            \fill[squarecolortwo] (0,0*\s) rectangle (\s,1*\s);
            \fill[squarecolortwo!20] (0,1*\s) rectangle (\s,2*\s);
            \fill[squarecolortwo] (0,2*\s) rectangle (\s,3*\s);
            \fill[squarecolortwo!20] (0,3*\s) rectangle (\s,4*\s);
            \fill[squarecolortwo] (0,4*\s) rectangle (\s,5*\s);
            \fill[squarecolortwo] (0,5*\s) rectangle (\s,6*\s);
            \fill[squarecolortwo] (0,6*\s) rectangle (\s,7*\s);
            \fill[squarecolortwo!20] (0,7*\s) rectangle (\s,8*\s);
        
            \draw (0,0) rectangle (\s,8*\s);
            \foreach \y in {1,2,3,4,5,6,7} {
                \draw (0,\y*\s) -- (\s,\y*\s);
            }
        \end{scope}

        \newcommand{\arrowshift}{1pt}
        \draw[->] ([xshift=2pt, yshift=\arrowshift]layer1.east) to[bend left=60] ([xshift=-2pt, yshift=\arrowshift]layer2.east);
        \draw[->] ([xshift=2pt, yshift=\arrowshift]layer2.east) to[bend left=60] ([xshift=-2pt, yshift=\arrowshift]layer3.east);
        \draw[->] ([xshift=2pt, yshift=\arrowshift]layer3.east) to[bend left=60] ([xshift=-2pt, yshift=\arrowshift]layer4.east);
        \draw[->] ([xshift=2pt, yshift=\arrowshift]layer4.east) to[bend left=60] ([xshift=-2pt, yshift=\arrowshift]layer5.east);

        \node[below right = 1.35cm and -0.85 cm of layer1, align = center, text width = 0.7cm, font = \scriptsize] (gcn1) {GCN};
        \node[below right = 1.35cm and -0.85cm of layer2, align = center, text width = 0.7cm, font = \scriptsize] (gcn2) {GCN};
        \node[below right = 1.35cm and -0.85cm of layer3, align = center, text width = 0.7cm, font = \scriptsize] (fconn) {Global mean};
        \node[below right = 1.35cm and -0.85cm of layer4, align = center, text width = 0.7cm, font = \scriptsize] (gmean) {Dropout};
        \node[below right = 1.35cm and -0.85cm of layer5, align = center, text width = 0.7cm, font = \scriptsize] (dropout) {Linear};

        \definecolor{Ared}{RGB}{255, 119, 119}
        \definecolor{Aredoutline}{RGB}{168, 12, 12}
        \definecolor{Bgreen}{RGB}{25, 225, 35} 
        \definecolor{Bgreenoutline}{RGB}{7, 105, 15}
        \definecolor{Cblue}{RGB}{0, 215, 255} 
        \definecolor{Cblueoutline}{RGB}{16, 51, 158}
        \node[blocknor, fill = Bgreen, draw = Bgreenoutline, minimum height = \blockheight-2em, text width = \blockwidth-2em, below = \flowverticaldist * 13.25 of star_gate2] (toolB) {Tool B};  
        \node[blocknor, fill = Ared, draw = Aredoutline, minimum height = \blockheight-2em, text width = \blockwidth-2em, left = \horizdist of toolB] (toolA) {Tool A};
        \node[blocknor, fill = Cblue, draw = Cblueoutline, minimum height = \blockheight-2em, text width = \blockwidth-2em, right = \horizdist of toolB] (toolC) {Tool C};        

    \end{tikzpicture}
    
    \caption{Illustration of the GNN method's design pipeline, where different node colors across GNN layers represent the evolution of node embeddings at each stage.}
    \label{fig:gnndiagram}
    \vspace{-1em}
\end{figure}
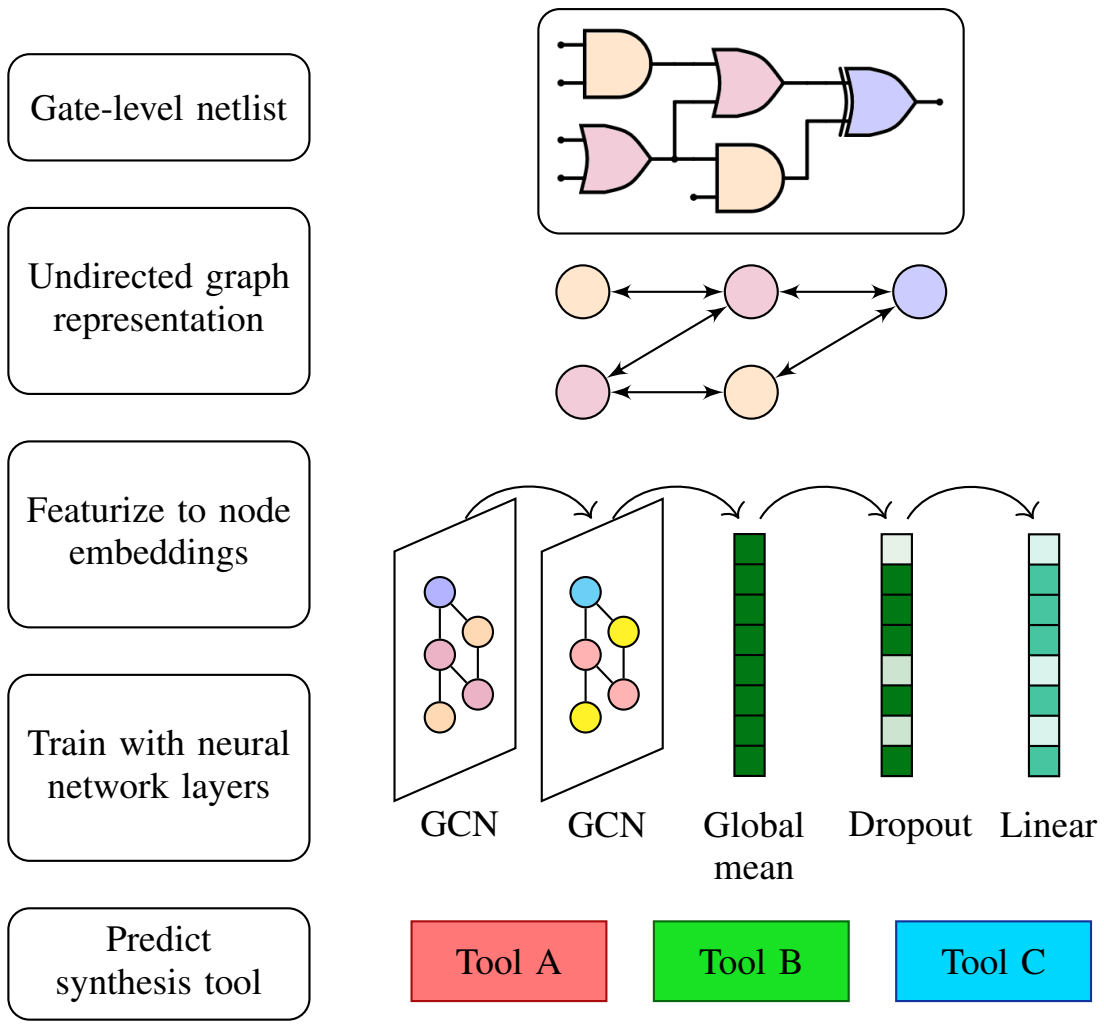

Drawing upon the GNN's inherent ability to learn connectivity and gate neighborhood information, this method transforms netlists to a graph representation and creates a neural network model to learn inter-gate relationships and identify the synthesis tool. In the first phase, the method parses each netlist, extracts instances and their port connections, and converts the netlist into an undirected graph, where gates are represented as graph nodes and wires as edges. Consistent with~\cite{hong2021circuit}, one-hot encoding is used to characterize different gate types and form feature vectors for the graph nodes.

In the second phase, we construct a GNN model and train it on the graph representation obtained in the previous step, as shown in Fig.~\ref{fig:gnndiagram}. The GNN model consists of two graph convolutional network (GCN) layers, followed by a linear (fully connected) layer, a global mean pooling layer, and a dropout layer. The two GCN layers convolve input graphs with ReLU activation; the first GCN layer captures features from the input nodes, and the second GCN layer learns even higher-level features from the outputs of the first layer. The global mean pooling layer aggregates node features into a single vector per graph, and the dropout layer reduces overfitting. 

At each epoch, we compute the cross entropy loss between the predicted class probabilities and the true labels. Next, the Adam optimization algorithm is employed to adjust the model's weights for loss minimization. The model is trained for a set number of epochs, repeatedly generating predictions, computing loss, and updating model weights in response.

\subsection{Hyperdimensional Computing}

We develop four HDC methods to reverse engineer the synthesis tool from gate-level netlists. Three methods adapt the path, ring, and star netlist encoding schemes proposed in~\cite{genssler2024CircuitHD} for circuit RE, while the fourth method features a novel bidirectional encoding algorithm. Although the four methods differ in their encoding schemes, they share the common objective of aggregating local gate information into a single hypervector representing the circuit. In general, each method consists of three stages: (i) a setup stage in which a circuit graph is formed from the input netlist; (ii) a graph exploration stage where the gates' local information is extracted; and (iii) a computation stage in which fundamental HDC operations are applied to map and aggregate the extracted information into a netlist-level hypervector.

\subsubsection{Fundamentals}

Our implementation uses real-valued hypervectors (specifically, floating-point values ranging from -1.0 to 1.0) to encode gates, gate neighborhoods, and entire netlists. In fact, all four encoding methods begin by generating a random hypervector for each gate type in the cell library. These hypervectors serve as reusable embeddings that map gates into the high-dimensional space. During the computation stage, all circuit gates are replaced with their corresponding gate type hypervector. Next, the fundamental HDC operations of permutation, binding, and bundling are applied to combine gate hypervectors. 

\emph{Permutation} acts on a single hypervector and generates a hypervector orthogonal to the input, storing information about sequential position; \emph{binding} acts on two hypervectors and produces a hypervector orthogonal to the inputs; and \emph{bundling} combines two hypervectors into a new hypervector that remains similar to the inputs. For real-valued hypervectors, permutation is implemented as a rotation of the input hypervector elements; binding is implemented as component-wise multiplication ($\otimes$) of the two inputs; and bundling is implemented as component-wise addition ($\oplus$). 

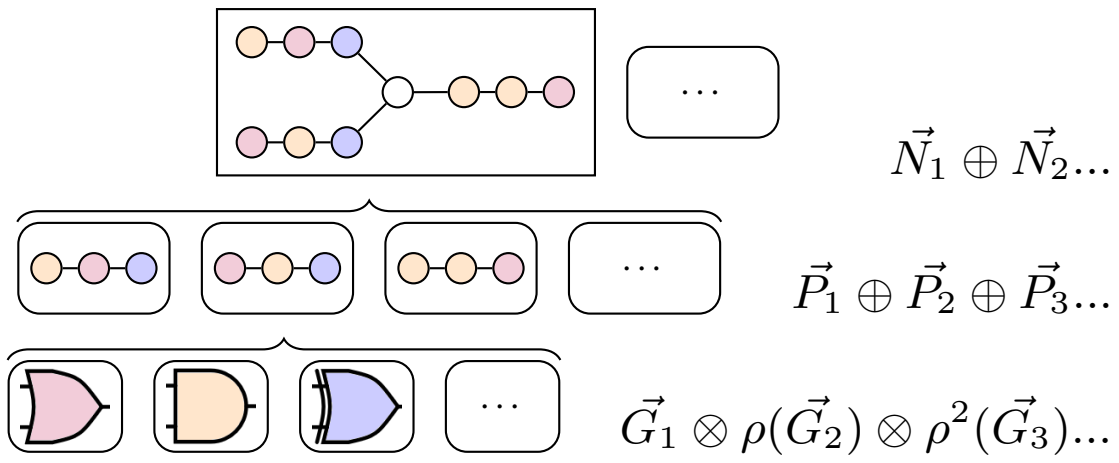
\begin{figure}
    \centering
    \begin{tikzpicture}[
          >=stealth,
          box1/.style={draw, rectangle, minimum width=2.5cm, minimum height=1.1cm, align=center, font = \scriptsize},
          box2/.style={draw, rectangle, minimum width=1cm, minimum height=0.6cm, align=center, rounded corners, font = \scriptsize},
          box3/.style={draw, rectangle, minimum width=0.75cm, minimum height=0.6cm, align=center, rounded corners, inner sep = 0pt, font = \scriptsize},
          eqtext/.style={anchor=west, align=left, font = \scriptsize},
          brace/.style={decorate, decoration={brace, amplitude=4pt}},
          node distance=4mm
        ]
        
        \node[box1] (nb1)                      {};
        \node[box2, right=2mm of nb1] (nb3)    {\dots};
        \node[mycircle, fill = white, minimum size = \tinycirclesize, inner sep = 0pt, left = -1.31cm of nb1] (p10) {};
        \node[mycircle, fill = purple!20, minimum size = \tinycirclesize, inner sep = 0pt, above left = 0.9*\tinyvertdist and 5*\tinyhorizdist of p10] (p11) {};
        \node[mycircle, fill = orange!20, minimum size = \tinycirclesize, inner sep = 0pt, left = \tinyhorizdist of p11] (p12) {};
        \node[mycircle, fill = blue!20, minimum size = \tinycirclesize, inner sep = 0pt, right = \tinyhorizdist of p11] (p13) {};
        \draw (p12) -- (p11);
        \draw (p11) -- (p13);
        \node[mycircle, fill = orange!20, minimum size = \tinycirclesize, inner sep = 0pt, above right = -0.15cm and 6*\tinyhorizdist of p10] (p21) {};
        \node[mycircle, fill = orange!20, minimum size = \tinycirclesize, inner sep = 0pt, left = \tinyhorizdist of p21] (p22) {};
        \node[mycircle, fill = purple!20, minimum size = \tinycirclesize, inner sep = 0pt, right = \tinyhorizdist of p21] (p23) {};
        \draw (p22) -- (p21);
        \draw (p21) -- (p23);
        \node[mycircle, fill = orange!20, minimum size = \tinycirclesize, inner sep = 0pt, below left = 0.9*\tinyvertdist and 5*\tinyhorizdist of p10] (p31) {};
        \node[mycircle, fill = purple!20, minimum size = \tinycirclesize, inner sep = 0pt, left = \tinyhorizdist of p31] (p32) {};
        \node[mycircle, fill = blue!20, minimum size = \tinycirclesize, inner sep = 0pt, right = \tinyhorizdist of p31] (p33) {};
        \draw (p32) -- (p31);
        \draw (p31) -- (p33);
        
        \draw (p10) -- (p13);
        \draw (p10) -- (p22);
        \draw (p10) -- (p33);        
        
        \node[eqtext, below right=-2mm and 6mm of nb3, font = \small] (eq1) {$\vec{N_1} \oplus \vec{N_2} ...$};
        
        \node[box2, below left =3mm and 3 mm of nb1] (p1) {};
        \node[mycircle, fill = purple!20, minimum size = \tinycirclesize, inner sep = 0pt] (p0_1) at (p1) {};
        \node[mycircle, fill = orange!20, minimum size = \tinycirclesize, inner sep = 0pt, left = \tinyhorizdist of p0_1] (p0_2) {};
        \node[mycircle, fill = blue!20, minimum size = \tinycirclesize, inner sep = 0pt, right = \tinyhorizdist of p0_1] (p0_3) {};
        \draw (p0_2) -- (p0_1);
        \draw (p0_1) -- (p0_3);
        
        \node[box2, right=2mm of p1] (p2) {};
        \node[mycircle, fill = orange!20, minimum size = \tinycirclesize, inner sep = 0pt] (p1_1) at (p2) {};
        \node[mycircle, fill = purple!20, minimum size = \tinycirclesize, inner sep = 0pt, left = \tinyhorizdist of p1_1] (p1_2) {};
        \node[mycircle, fill = blue!20, minimum size = \tinycirclesize, inner sep = 0pt, right = \tinyhorizdist of p1_1] (p1_3) {};
        \draw (p1_2) -- (p1_1);
        \draw (p1_1) -- (p1_3);
        
        \node[box2, right=2mm of p2] (p3) {};
        \node[mycircle, fill = orange!20, minimum size = \tinycirclesize, inner sep = 0pt] (p2_1) at (p3) {};
        \node[mycircle, fill = orange!20, minimum size = \tinycirclesize, inner sep = 0pt, left = \tinyhorizdist of p2_1] (p2_2) {};
        \node[mycircle, fill = purple!20, minimum size = \tinycirclesize, inner sep = 0pt, right = \tinyhorizdist of p2_1] (p2_3) {};
        \draw (p2_2) -- (p2_1);
        \draw (p2_1) -- (p2_3);
        
        \node[box2, right=2mm of p3] (p4) {\dots};
        
        \node[eqtext, below left =3mm and -17.3mm of eq1, font = \small] (eq2) {$\vec{P_1} \oplus \vec{P_2} \oplus \vec{P_3} ...$};
        
        \node[box3, below left =3mm and -7 mm of p1] (g1) {\includegraphics[height=0.5cm]{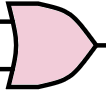}}; 
        \node[box3, right=2mm of g1] (g2) {\includegraphics[height=0.5cm]{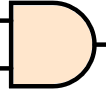}};
        \node[box3, right=2mm of g2] (g3) {\includegraphics[height=0.5cm]{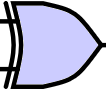}};
        \node[box3, right=2mm of g3] (g4) {\dots};

        \node[eqtext, below left=3mm and -23.7mm of eq2, font = \small] (eq3) {$\vec{G_1} \otimes \rho  (\vec{G_2}) \otimes \rho^2(\vec{G_3}) ...$};
        
        \draw[brace] (p1.north west) -- (p4.north east);
        
        \draw[brace] (g1.north west) -- (g4.north east);

    \end{tikzpicture}
    \caption{Hierarchy of the node-based encoding process, where HDC operations iteratively encode each ``level'' (gate-level, path-level, and neighborhood-level) into a hypervector component for the level above it, ultimately forming a single hypervector for a netlist.}
    \label{fig:hvencoding}
    \vspace{-1em}
\end{figure}

\subsubsection{Path Encoding Principles}

During the graph exploration stage, this encoding scheme finds paths from every primary input of the circuit to every primary output. In the computation stage, the n-gram method for HDC encoding is implemented. A sliding window of length \emph{n} moves along every path. For the gates inside a given n-gram window, the corresponding gate type hypervector is permuted \emph{i} times, where \emph{i} is a zero-indexed value indicating the gate's position in the window. The next step binds the permuted gate hypervectors into a single n-gram hypervector, and then bundles all n-gram hypervectors into a single path hypervector. Lastly, all path hypervectors are bundled into a single netlist hypervector.

\subsubsection{Node-Based Encoding Principles}

The following three netlist encoding methods (ring, star, and the novel bidirectional approach) fall under the category of node-based encoding schemes. These methods examine every individual gate in a circuit and apply a search algorithm to extract its neighboring gates. The set of extracted gates forms a ``neighborhood'' that surrounds the currently examined gate and captures its local structural context.

In the first step of the computation stage, each gate in the circuit is mapped to its corresponding hypervector. Second, the node-based encoding procedure permutes gate hypervectors according to their i-th location in a path or level (i.e., their positional index inside a subset of gates within the neighborhood). Third, the permuted gate hypervectors are combined to form a path or level hypervector, and the resulting path or level hypervectors are combined to form the neighborhood hypervector. These three steps are repeated for every gate and its neighborhood in the netlist, until all the assembled neighborhood hypervectors are bundled into a single hypervector encoding the entire circuit. The algorithms for constructing paths or levels, and for combining gate hypervectors into path or level hypervectors, are described as follows.

\subsubsection{Ring Encoding Specifics}
\label{sec:ring}

In the setup stage, netlists are represented as undirected graphs, which are implemented as adjacency lists. The method builds a dictionary mapping every net to the gates it drives (fan-out) and the gates that drive it (fan-in). While iterating over this dictionary, the method creates graph edges between the drivers and sinks of each net. Then, a breadth first search (BFS) is performed, up to a specified depth \emph{d}, at each gate. The BFS returns a neighborhood consisting of \emph{d} levels of gates; during computation, the gate hypervectors at each level of depth \emph{i} are permuted \emph{i} times (where~\emph{i} ranges from 0 to \emph{d}), and then bundled to form the corresponding level hypervector. Level hypervectors are subsequently bundled together to form the neighborhood hypervector.

\newcommand{\smallestvert}{0.05cm}

\subsubsection{Star Encoding Specifics}
\label{sec:star}

In the setup stage, netlists are again represented as undirected graphs, using the previously described net-to-gate mapping. In the graph exploration stage, a DFS is performed, up to a specified depth \emph{d}, at each gate, collecting multiple paths from the gate's neighbors. During the computation stage, gate hypervectors are permuted according to their \emph{i}-th position in a path, where \emph{i} begins at zero; this indexing method captures the sequential order of gates, which is critical for representing DFS results. The permuted gate hypervectors are then bound together to form a path hypervector, and the resulting path hypervectors are bundled to form the neighborhood hypervector. Fig.~\ref{fig:hvencoding} depicts the hierarchy of node-based encoding operations for star encoding.

\begin{figure}
    \centering
    \begin{tikzpicture} [node distance = 2.5 cm, auto] 
        \node [draw, rounded corners] (normalcircuit) {\includegraphics[height=1.25cm]{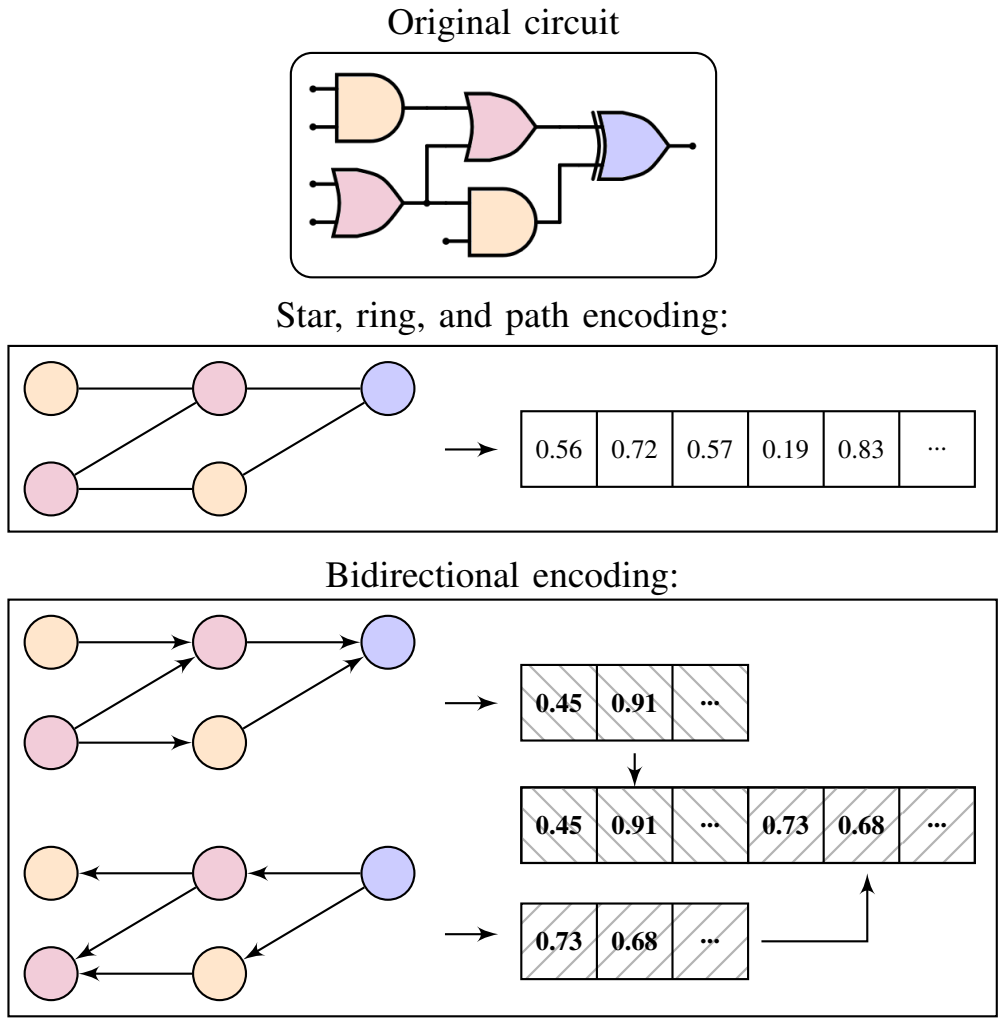}};
        \node[above= -0.06cm of normalcircuit, font = \scriptsize] (circuit_label) {Original circuit};

        \node[mycircle, fill = orange!20, minimum size = \smallercirclesize, below left = 0.6cm and 1.45cm of normalcircuit] (star_gate1) {};
        \node[mycircle, fill = purple!20, minimum size = \smallercirclesize, right = \flowhorizontaldist of star_gate1] (star_gate2) {};
        \node[mycircle, fill = blue!20, minimum size = \smallercirclesize, right = \flowhorizontaldist of star_gate2] (star_gate3) {};
        \node[mycircle, fill = purple!20, minimum size = \smallercirclesize, below = \flowverticaldist of star_gate1] (star_gate4) {};
        \node[mycircle, fill = orange!20, minimum size = \smallercirclesize, below = \flowverticaldist of star_gate2] (star_gate5) {};

        \draw (star_gate1) -- (star_gate2); 
        \draw (star_gate2) -- (star_gate3); 
        \draw (star_gate4) -- (star_gate2); 
        \draw (star_gate4) -- (star_gate5); 
        \draw (star_gate5) -- (star_gate3); 

        \begin{scope}[shift={(star_gate3.east)}, xshift=0.7cm, yshift = -0.65cm] 
            \draw (0,0) rectangle (3,0.5);   
            \foreach \x in {0.5,1,1.5,2,2.5} {\draw (\x,0) -- (\x,0.5);}
            \foreach \i/\txt in {0/0.56,1/0.72,2/0.57,3/0.19,4/0.83,5/{...}} {
            \node[font=\tiny] at (\i*0.5+0.25,0.25) {\txt};
            }
        \end{scope}
        \node[below right = 0.15cm and 0 cm of star_gate3] (star_connect1) {};
        \node[below right = 0.15cm and 0.6 cm of star_gate3] (star_connect2) {};
        \path[line] (star_connect1) -- (star_connect2);
        \node[below right = 0.45cm and 3.55cm of star_gate3, font = \tiny] (star_hv) {};
        \scoped[on background layer]
        \node[fill = white] (back) [closeFIT = (star_gate1) (star_gate2) (star_gate3) (star_gate4) (star_gate5) (star_hv)] {};
        \node[above= -0.06cm of back, font = \scriptsize] (back_label) {Star, ring, and path encoding:};

        \node[mycircle, fill = orange!20, minimum size = \smallercirclesize, below = 0.65cm of star_gate4] (bidr_gate1) {};
        \node[mycircle, fill = purple!20, minimum size = \smallercirclesize, right = \flowhorizontaldist of bidr_gate1] (bidr_gate2) {};
        \node[mycircle, fill = blue!20, minimum size = \smallercirclesize, right = \flowhorizontaldist of bidr_gate2] (bidr_gate3) {};
        \node[mycircle, fill = purple!20, minimum size = \smallercirclesize, below = \flowverticaldist of bidr_gate1] (bidr_gate4) {};
        \node[mycircle, fill = orange!20, minimum size = \smallercirclesize, below = \flowverticaldist of bidr_gate2] (bidr_gate5) {};

        \path[line] (bidr_gate1) -- (bidr_gate2); 
        \path[line] (bidr_gate2) -- (bidr_gate3); 
        \path[line] (bidr_gate4) -- (bidr_gate2); 
        \path[line] (bidr_gate4) -- (bidr_gate5); 
        \path[line] (bidr_gate5) -- (bidr_gate3); 

        \newcommand{\patterncolor}{black!30}

        \begin{scope}[shift={(bidr_gate3.east)}, xshift=0.7cm, yshift = -0.65cm]
            \draw [pattern={Lines[angle=-45,distance={4pt}]}, pattern color=\patterncolor] (0,0) rectangle (1.5,0.5);
            \foreach \x in {0.5,1} { \draw (\x,0) -- (\x,0.5); }
            \foreach \i/\txt in {0/0.45,1/0.91,2/{...}} { \node[font=\tiny] (righthv\i) at (\i*0.5+0.25,0.25) {\textbf{\txt}}; }
            \node[] (right_hv) {};
        \end{scope}
        \node[below right = 0.15cm and 0 cm of bidr_gate3] (bidr_connect1) {};
        \node[below right = 0.15cm and 0.6 cm of bidr_gate3] (bidr_connect2) {};
        \path[line] (bidr_connect1) -- (bidr_connect2);

        \node[mycircle, fill = orange!20, minimum size = \smallercirclesize, below = 0.5cm of bidr_gate4] (bidl_gate1) {};
        \node[mycircle, fill = purple!20, minimum size = \smallercirclesize, right = \flowhorizontaldist of bidl_gate1] (bidl_gate2) {};
        \node[mycircle, fill = blue!20, minimum size = \smallercirclesize, right = \flowhorizontaldist of bidl_gate2] (bidl_gate3) {};
        \node[mycircle, fill = purple!20, minimum size = \smallercirclesize, below = \flowverticaldist of bidl_gate1] (bidl_gate4) {};
        \node[mycircle, fill = orange!20, minimum size = \smallercirclesize, below = \flowverticaldist of bidl_gate2] (bidl_gate5) {};

        \path[line] (bidl_gate2) -- (bidl_gate1); 
        \path[line] (bidl_gate3) -- (bidl_gate2); 
        \path[line] (bidl_gate2) -- (bidl_gate4); 
        \path[line] (bidl_gate5) -- (bidl_gate4); 
        \path[line] (bidl_gate3) -- (bidl_gate5); 

        \begin{scope}[shift={(bidl_gate3.east)}, xshift=0.7cm, yshift = -0.7cm] 
            \draw [pattern={Lines[angle=45, distance={4pt}]},pattern color=\patterncolor] (0,0) rectangle (1.5,0.5);
            \foreach \x in {0.5,1} { \draw (\x,0) -- (\x,0.5); }
            \foreach \i/\txt in {0/0.73,1/0.68,2/{...}} { \node[font=\tiny] (lefthv\i) at (\i*0.5+0.25,0.25) {\textbf{\txt}}; }
            \node[] (left_hv) {};
        \end{scope}
        \node[below right = 0.15cm and 0 cm of bidl_gate3] (bidl_connect1) {};
        \node[below right = 0.15cm and 0.6 cm of bidl_gate3] (bidl_connect2) {};
        \path[line] (bidl_connect1) -- (bidl_connect2);

        \begin{scope}[shift={(bidr_gate3.east)}, xshift=0.7cm, yshift = -1.46cm]
            \draw (0,0) rectangle (3,0.5);   
            \draw [pattern={Lines[angle=-45,distance={4pt}]}, pattern color=\patterncolor] (0,0) rectangle (1.5,0.5);
            \draw [pattern={Lines[angle=45, distance={4pt}]},pattern color=\patterncolor] (1.5,0) rectangle(3,0.5);
            \foreach \x in {0.5,1,1.5,2,2.5} {\draw (\x,0) -- (\x,0.5);}
            \foreach \i/\txt in {0/0.45,1/0.91,2/{...}} {
                \node[font=\tiny, color=black] (finalhv\i) at (\i*0.5+0.25,0.25) {\textbf{\txt}};
                \node[] (concat_hv) {};
            }
            \foreach \i/\txt in {3/0.73,4/0.68,5/{...}} {
                \node[font=\tiny, color=black] (finalhv\i) at (\i*0.5+0.25,0.25) {\textbf{\txt}};
                \node[] (concat_hv) {};
            }
        \end{scope}  
        \node[below = -0.1cm of righthv1] (righthv_mid) {};
        \path[line] (righthv_mid) 
            -- ++(0, -0.35) 
            (finalhv1);
        \node[right = -0.1cm of lefthv2] (lefthv_end) {};
        \path[line] (lefthv_end.east) 
            -- ++(0.7,0)
            -- ++(0,0.45)
            (finalhv4); 
        
        \node[below right = 0.45cm and 3.55cm of bidl_gate3, font = \tiny] (bidir_hv) {};
        \scoped[on background layer]
        \node[fill = white] (back2) [closeFIT = (bidr_gate1) (bidr_gate2) (bidr_gate3) (bidr_gate4) (bidr_gate5) (bidl_gate1) (bidl_gate2) (bidl_gate3) (bidl_gate4) (bidl_gate5) (bidir_hv)] {};
        \node[above= -0.1cm of back2, font = \scriptsize] (back2_label) {Bidirectional encoding:};
    \end{tikzpicture}
    \caption{Visualization of circuit graphs for different encodings, as well as differences in hypervector construction.}
    \vspace{-1em}
    \label{fig:circuitgraph}
\end{figure}

\subsubsection{Bidirectional Encoding}
\label{sec:bidir}

Compared to the undirected graph used in ring and star encoding, a directed graph provides a more accurate representation of a circuit because it captures the signal flow directionality from input to output~\cite{he2021arithmetic}. However, a single directed graph representation can lose neighborhood information due to lower edge density~\cite{genssler2024CircuitHD}. To overcome this limitation, we develop a novel HDC encoding method that allows the HDC model to learn information from both the forward (input-to-output) and reverse (output-to-input) directions of signal flow. We term the proposed method bidirectional encoding.

In the bidirectional encoding method, a netlist is transformed into two directed graphs. Although the net-to-gate mapping described in the earlier encoding schemes is retained, our method organizes gate connections following the input to output flow of each net into one graph, and gate connections following the output to input flow of each net into another graph, thus forming a pair of directed graphs that ``flow'' in opposite directions while drawing upon the same set of gates from the netlist. This approach restores a high level of neighborhood information, addressing the limitation of a directed graph representation. It also captures the signal flow directionality inherent to circuits, addressing the limitation of an undirected graph representation.

Following the construction of these directed graphs, bidirectional encoding proceeds similarly to star encoding, with a few notable differences. Gate type hypervectors are set to half the specified hypervector dimension. A DFS is performed at each gate in the pair of graphs, forming two separate collections of neighborhoods. The node-based encoding process is then applied separately to each graph, forming two distinct hypervectors, each representing an entire circuit. These hypervectors are concatenated into a single hypervector, unifying the gate neighborhood information from opposite flow directions of the netlist. Although our usage of two directed graphs is inspired by ABGNN, our method differs in a key aspect: we concatenate the netlist-level vectors of the directed graphs at the end of the encoding process, whereas ABGNN concatenates all feature embeddings at the gate-level during the intermediate stages. Fig.~\ref{fig:circuitgraph} depicts the hypervector construction of bidirectional encoding, in comparison with path, ring, and star encoding.

Equation (\ref{eq:bidirectional}) represents the bidirectional encoding computation, where $\vec{C}_{\mathrm{bi}}$ denotes the final hypervector output, $V$ is the set of gates in the circuit, $\mathcal{P}_g^{\rightarrow}$ and $\mathcal{P}_g^{\leftarrow}$ represent the two sets of DFS paths in opposite directions originating from gate $g$, $d$ is the length of path $p$, and $\vec{G}_{p_i}$ is the hypervector associated with the $i$-th gate along path $p$. The operator $\rho^{i}(\cdot)$ denotes an $i$-position permutation, and $\Vert$ denotes vector concatenation.

\vspace{-0.5em}

\begin{equation}
\resizebox{0.9\columnwidth}{!}{$
\displaystyle
\vec{C}_{\mathrm{bi}}
=
\left[
\sum_{g\in V}
\sum_{p\in\mathcal{P}_g^{\rightarrow}}
\prod_{i=0}^{d-1}
\rho^i\!\left(\vec{G}_{p_i}\right)
\right]
\mathbin{\Vert}
\left[
\sum_{g\in V}
\sum_{p\in\mathcal{P}_g^{\leftarrow}}
\prod_{i=0}^{d-1}
\rho^i\!\left(\vec{G}_{p_i}\right)
\right]
$}
\label{eq:bidirectional}
\end{equation}

\vspace{0.5em}

From (\ref{eq:bidirectional}), it can be observed that the bundling operations of node-based encoding remove the neighborhood groupings given by the search stage; in other words, the bundling operations can be simplified into a sum of all path hypervectors. As an inadvertent consequence, frequently occurring paths will ``dominate'' the values in the final hypervector, obscuring rarer neighborhood structures in the circuit, and possibly smoothing out differences between the synthesis tools. Therefore, we introduce an additional revision to bidirectional encoding. This revision counts how many times each distinct path occurs across all neighborhoods, then weights each distinct path hypervector by its count raised to the power of $\alpha$, in a form of ``dampening'' inspired by power normalization~\cite{perronnin2010power}. This dampening is modeled in equation (\ref{eq:bidirectional2}), where $\mathcal{P}^{\rightarrow}$ and $\mathcal{P}^{\leftarrow}$ are the sets of distinct fan-out and fan-in paths found from all gates in the netlist, $n_p^{\rightarrow}$ and $n_p^{\leftarrow}$ are the number of times path $p$ occurs in the two directions, and $\alpha$ is the dampening exponent ($\alpha =$ 0.25).

\vspace{-0.5em}
\begin{equation}
  \resizebox{0.9\columnwidth}{!}{$
  \displaystyle
  \vec{C}_{\mathrm{bi}}
  =
  \left[
  \sum_{p\in\mathcal{P}^{\rightarrow}}
  \left(n_p^{\rightarrow}\right)^{\alpha}
  \prod_{i=0}^{d-1}
  \rho^i\!\left(\vec{G}_{p_i}\right)
  \right]
  \mathbin{\Vert}
  \left[
  \sum_{p\in\mathcal{P}^{\leftarrow}}
  \left(n_p^{\leftarrow}\right)^{\alpha}
  \prod_{i=0}^{d-1}
  \rho^i\!\left(\vec{G}_{p_i}\right)
  \right]
  $}
  \label{eq:bidirectional2}
  \end{equation}

Dampened bidirectional encoding assumes that the most common paths across different designs tend to be composed of the same sequences of gate types, regardless of the synthesis tool. As a corollary, their counts mainly reflect the design's size and function rather than the tool that synthesized it. The implicit hypothesis is that rarer paths may be more representative of specialized inference, optimization, and technology-mapping patterns that are unique to a synthesis tool; therefore, their influence should be increased by reducing the dominance of frequently occurring paths.

\subsubsection{Optimizations}

\newcommand{\barspacing}{0.5}

\definecolor{hlsPath}{HTML}{DB5F57}
\definecolor{hlsRing}{HTML}{57DB5F}
\definecolor{hlsStar}{HTML}{5F57DB}
\definecolor{hlsBidirectional}{HTML}{DB57D3}
\definecolor{hlsDampened}{HTML}{57D3DB}

\definecolor{mutedPath}{HTML}{CC5F5F}
\definecolor{mutedRing}{HTML}{7DAC61}
\definecolor{mutedStar}{HTML}{9273C5}
\definecolor{mutedBidirectional}{HTML}{419F99} 
\definecolor{mutedDampened}{HTML}{4B82C1}

\definecolor{mutedSVM}{HTML}{D49636}
\definecolor{mutedGNN}{HTML}{B65B85}

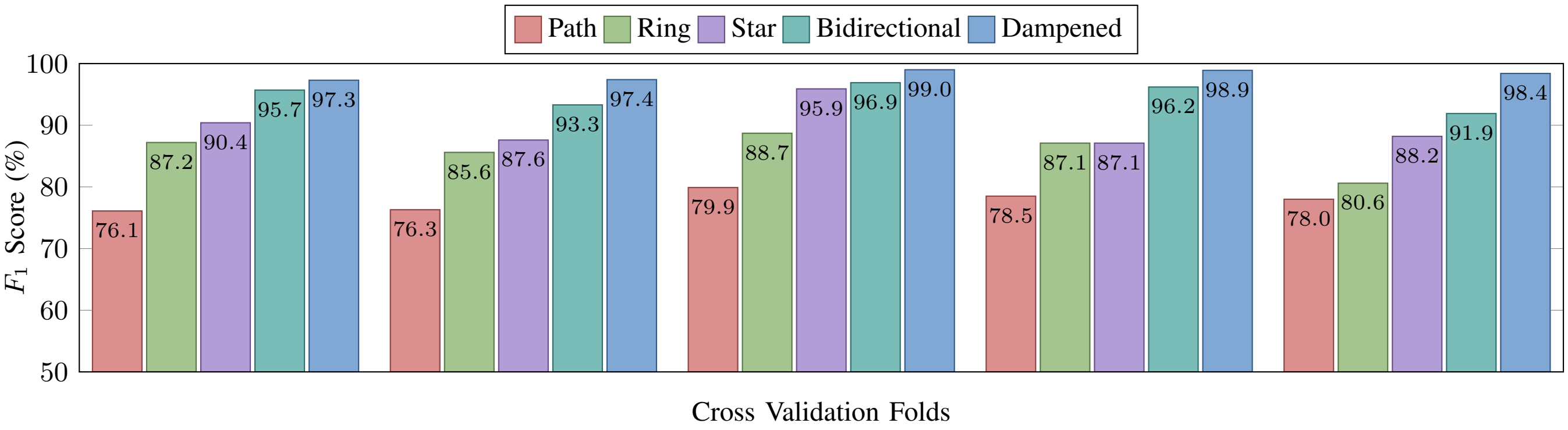
\begin{figure*}
\centering
\begin{tikzpicture}
\begin{axis}[
    ybar,
    axis on top,
    ymin=50,
    ymax=100,
    ytick distance=10,
    xmin=-0.7,
    xmax=26.7,
    xticklabel=\empty,
    xtick style={draw=none},
    font=\small,
    width=0.93\textwidth,
    scale only axis,
    nodes near coords={
        \pgfmathprintnumber[fixed, precision=1, fixed zerofill]{\pgfplotspointmeta}
    },
    every node near coord/.append style={
        anchor=south, yshift=-12pt, color=black, font=\scriptsize
    },
    enlarge x limits=false,
    bar shift=0pt,
    bar width=16pt,
    height=3.5cm,
    ylabel={$F_1$ Score (\%)},
    xlabel={Cross Validation Folds},
    xlabel style={yshift=5pt},
    ylabel style={yshift=-8pt},
    legend style={
        at={(0.5,1.03)}, anchor=south, legend columns=5
    },
    legend image post style={xscale=0.5, yscale=1.5},
]


\addplot+[fill=mutedPath!70, area legend, draw=mutedPath!70!black] coordinates {(0,76.1) (5.5,76.3) (11,79.9) (16.5,78.5) (22,78.0)};
\addplot+[fill=mutedRing!70, area legend, draw=mutedRing!70!black] coordinates {(1,87.2) (6.5,85.6) (12,88.7) (17.5,87.1) (23,80.6)};
\addplot+[fill=mutedStar!70, area legend, draw=mutedStar!70!black] coordinates {(2,90.4) (7.5,87.6) (13,95.9) (18.5,87.1) (24,88.2)};
\addplot+[fill=mutedBidirectional!70, area legend, draw=mutedBidirectional!70!black] coordinates {(3,95.7) (8.5,93.3) (14,96.9) (19.5,96.2) (25,91.9)};
\addplot+[fill=mutedDampened!70, area legend, draw=mutedDampened!70!black] coordinates {(4,97.3) (9.5,97.4) (15,99.0) (20.5,98.9) (26,98.4)};

\legend{Path, Ring, Star, Bidirectional, Dampened}

\end{axis}
\end{tikzpicture}
\caption{$F_1$ scores of the HDC encoding techniques after 5-fold cross validation.}
\label{fig:kfold}
\end{figure*}

We find that with larger netlists, on the scale of tens to hundreds of thousands of gates, the computational complexity and resulting runtime can become prohibitive for node-based encoding. Since an undirected graph produces more neighbors per gate than our bidirectional encoding, even gates with a small fan-in/fan-out can potentially cause the DFS search space to explode, as the traversal repeatedly explores clock or control signals. To address this, we introduce several optimizations. First, the BFS and DFS implementations halt upon reaching a primary input or output. Second, a form of memoization is implemented, in which a dictionary maps specific gate sequences to their encoded hypervectors, periodically adding a new entry after a new path is encoded and avoiding the recomputation of costly hypervector operations for frequently occurring structures (such as data register fan-ins, feedback loops, and arithmetic operations). The same optimizations are applied to bidirectional and path encoding, despite their shorter runtime, in order to ensure a fair comparison.

\subsubsection{Training and Evaluation}

An advantage of HDC is its relatively straightforward training process compared to conventional ML models. For every class in the dataset, the method bundles all corresponding hypervectors, forming a class hypervector that is similar to all of its constituent data points. During inference, the method computes the cosine similarity between a given test netlist's hypervector and each class hypervector. The class hypervector with the highest similarity is selected, and its corresponding class label is used as the synthesis tool prediction. 

The train-test split for the GNN and HDC methods is performed at the ``design level,'' meaning that netlists synthesized from the same RTL design are grouped together, and assigned entirely to either the training set or the test set. This grouping prevents data leakage between the training and test sets.

\section{Results}
\label{sec:results}

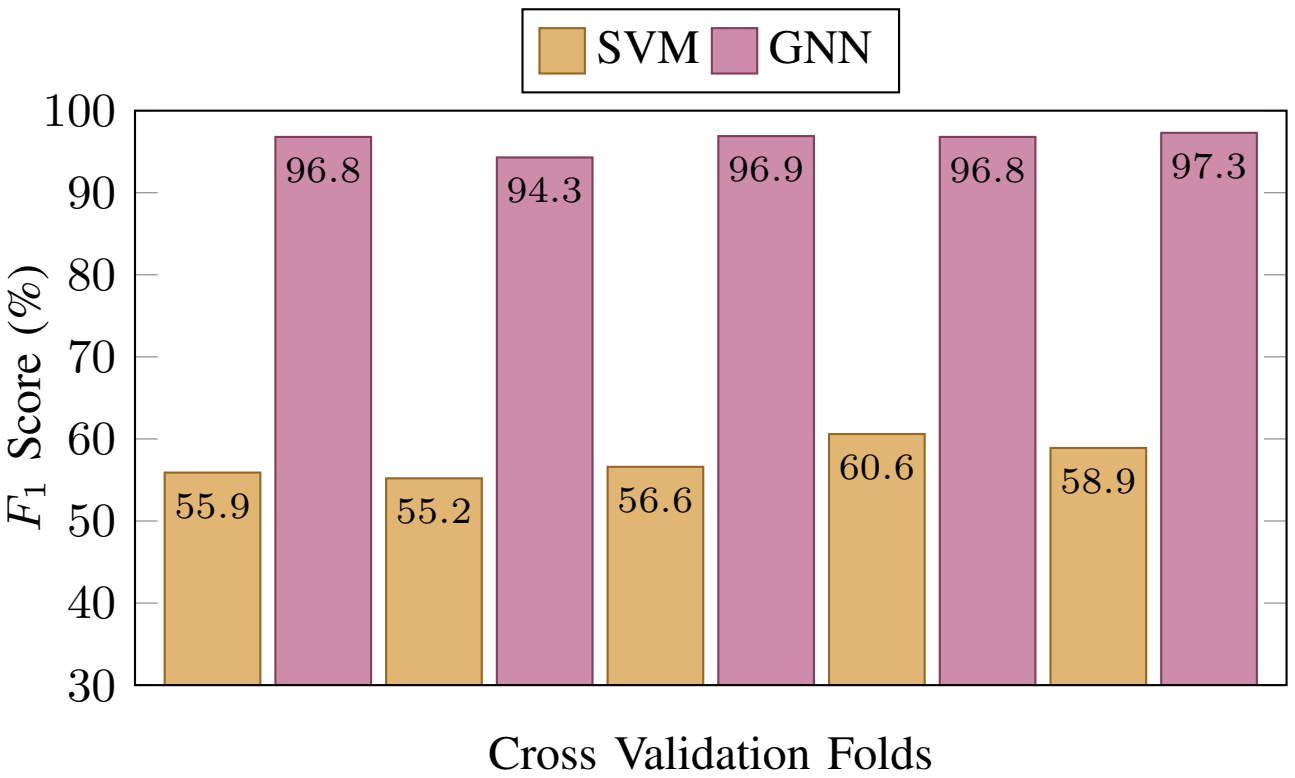
\begin{figure}
\centering
\begin{tikzpicture}
\begin{axis}[
    ybar,
    axis on top,
    ymin=30,
    ymax=100,
    ytick distance=10,
    xmin=-0.7,
    xmax=9.7,
    xticklabel=\empty,
    xtick style={draw=none},
    font=\small,
    width=0.86\columnwidth,
    scale only axis,
    nodes near coords={
        \pgfmathprintnumber[fixed, precision=1, fixed zerofill]{\pgfplotspointmeta}
    },
    every node near coord/.append style={
        anchor=south, yshift=-12pt, color=black, font=\scriptsize
    },
    enlarge x limits=false,
    bar shift=0pt,
    bar width=18pt,
    height=3.8cm,
    ylabel={$F_1$ Score (\%)},
    xlabel={Cross Validation Folds},
    xlabel style={yshift=5pt},
    ylabel style={yshift=-8pt},
    legend style={
        at={(0.5,1.03)}, anchor=south, legend columns=2
    },
    legend image post style={xscale=0.5, yscale=1.5},
]


\addplot+[fill=mutedSVM!70, area legend, draw=mutedSVM!70!black] coordinates {(0,55.9) (2,55.2) (4,56.6) (6,60.6) (8,58.9)};
\addplot+[fill=mutedGNN!70, area legend, draw=mutedGNN!70!black] coordinates {(1,96.8) (3,94.3) (5,96.9) (7,96.8) (9,97.3)};

\legend{SVM, GNN}

\end{axis}
\end{tikzpicture}
\caption{$F_1$ scores of baseline SVM and GNN techniques after 5-fold cross validation.}
\label{fig:kfoldgnn}
\end{figure}

\begin{figure}
    \centering  
    \begin{subfigure}[b]{0.2\textwidth}
        \includegraphics[width=\linewidth, trim={0cm 0cm 0cm 0.8cm}, clip]{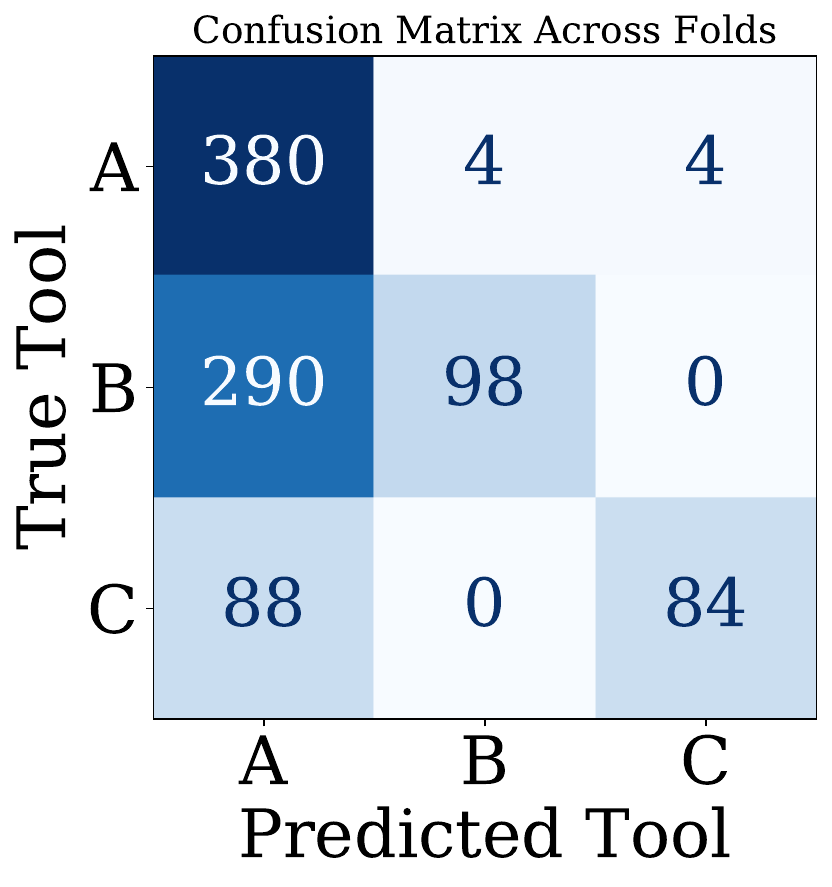}
        \caption{SVM}
        \label{fig:svmcm}
    \end{subfigure}
    \begin{subfigure}[b]{0.2\textwidth}
        \includegraphics[width=\linewidth, trim={0cm 0cm 0cm 0.8cm}, clip]{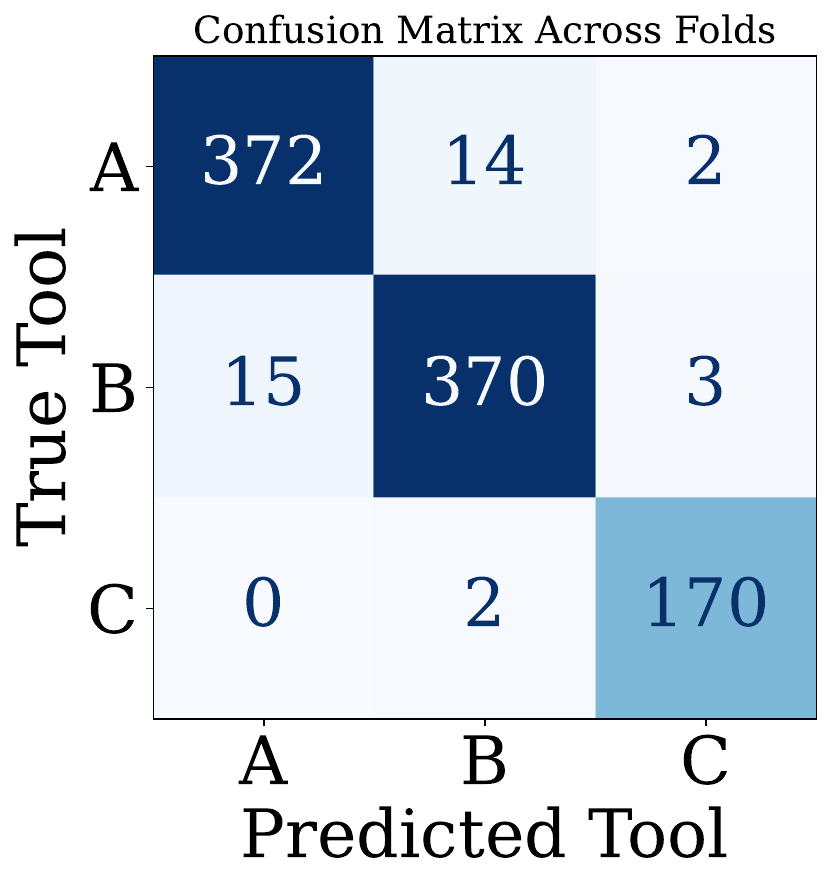}
        \caption{GNN}
        \label{fig:gnncm}
    \end{subfigure}
    \begin{subfigure}[b]{0.2\textwidth}
        \includegraphics[width=\linewidth, trim={0cm 0cm 0cm 0.8cm}, clip]{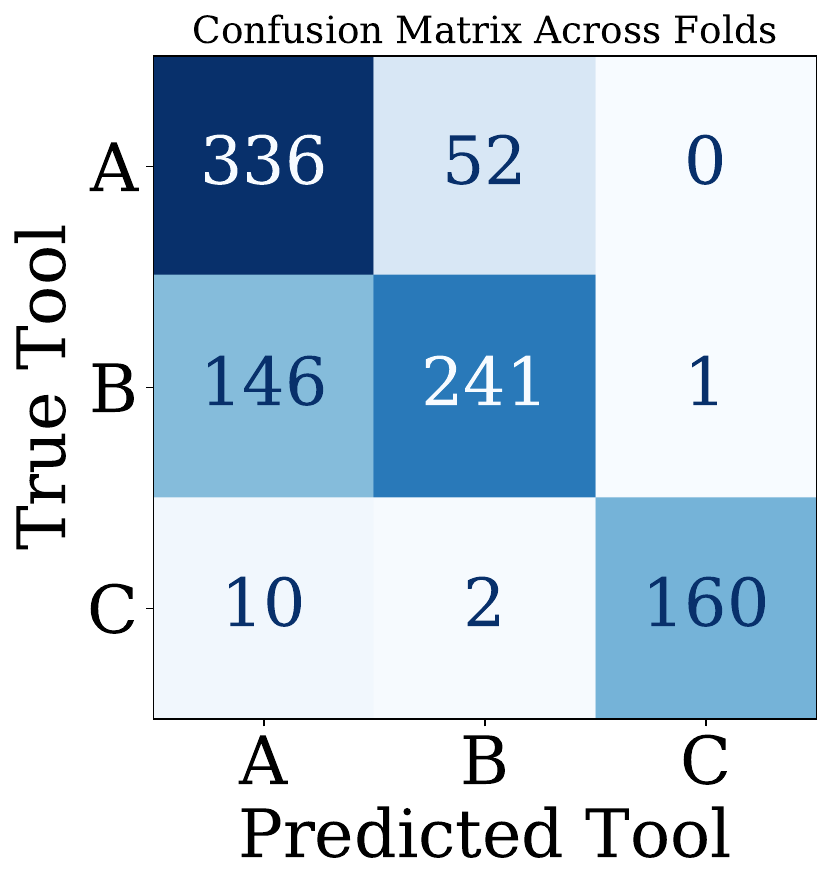}
        \caption{Path encoding}
        \label{fig:pathcm}
    \end{subfigure}
    \begin{subfigure}[b]{0.2\textwidth}
        \includegraphics[width=\linewidth, trim={0cm 0cm 0cm 0.8cm}, clip]{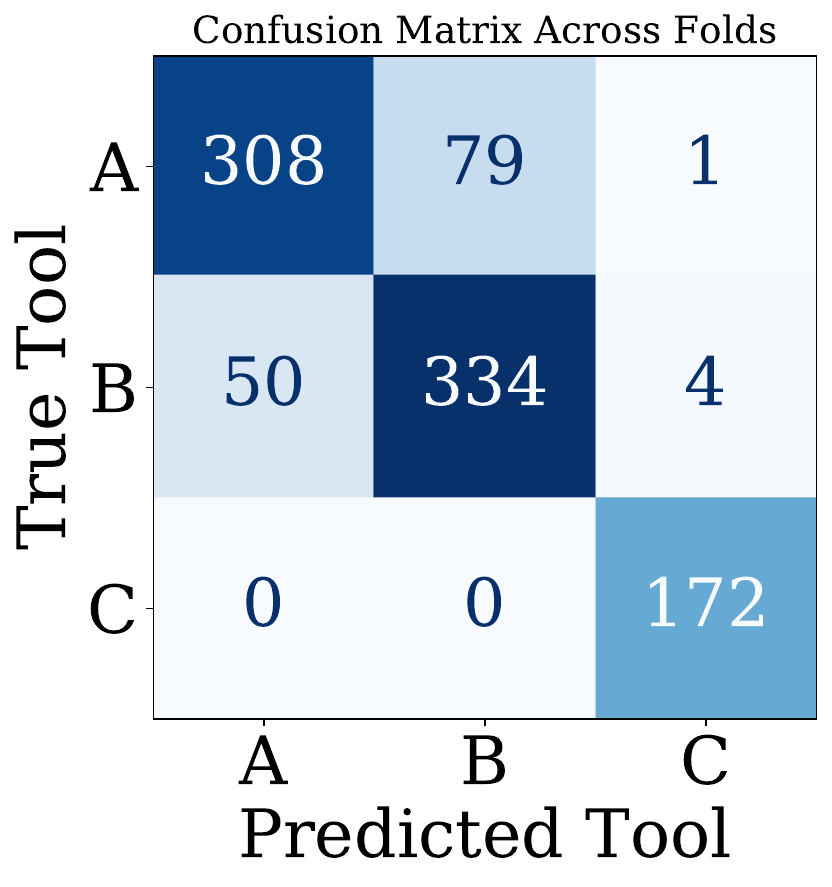}
        \caption{Ring encoding}
        \label{fig:ringcm}
    \end{subfigure}
    \begin{subfigure}[b]{0.2\textwidth}
        \includegraphics[width=\linewidth, trim={0cm 0cm 0cm 0.8cm}, clip]{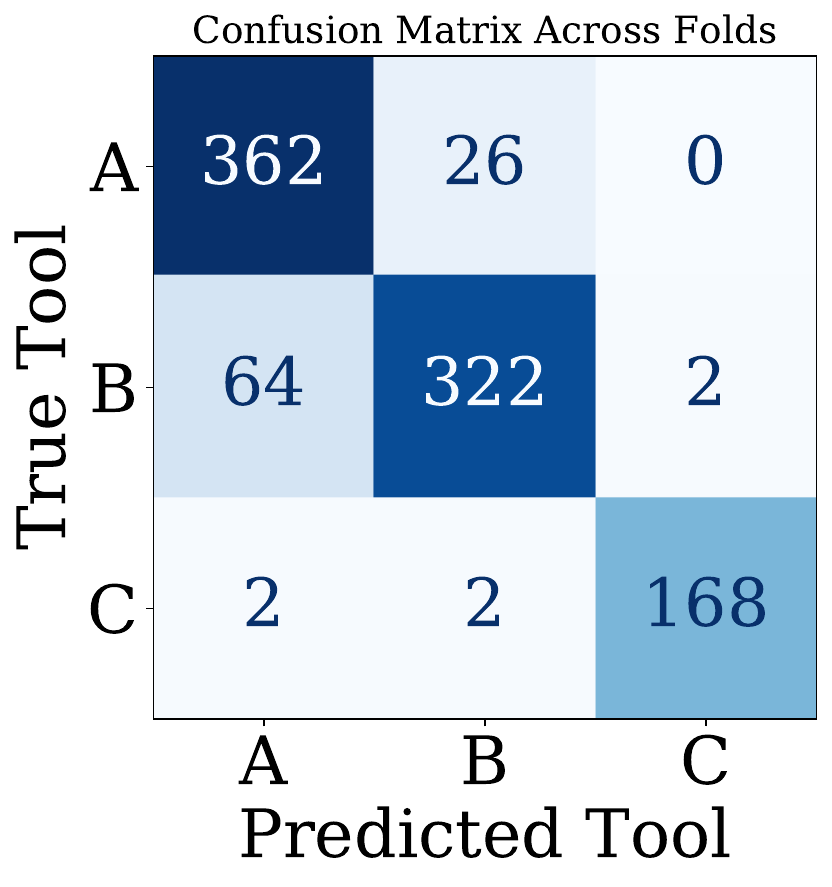}
        \caption{Star encoding}
        \label{fig:starcm}
    \end{subfigure}
    \begin{subfigure}[b]{0.2\textwidth}
        \includegraphics[width=\linewidth, trim={0cm 0cm 0cm 0.8cm}, clip]{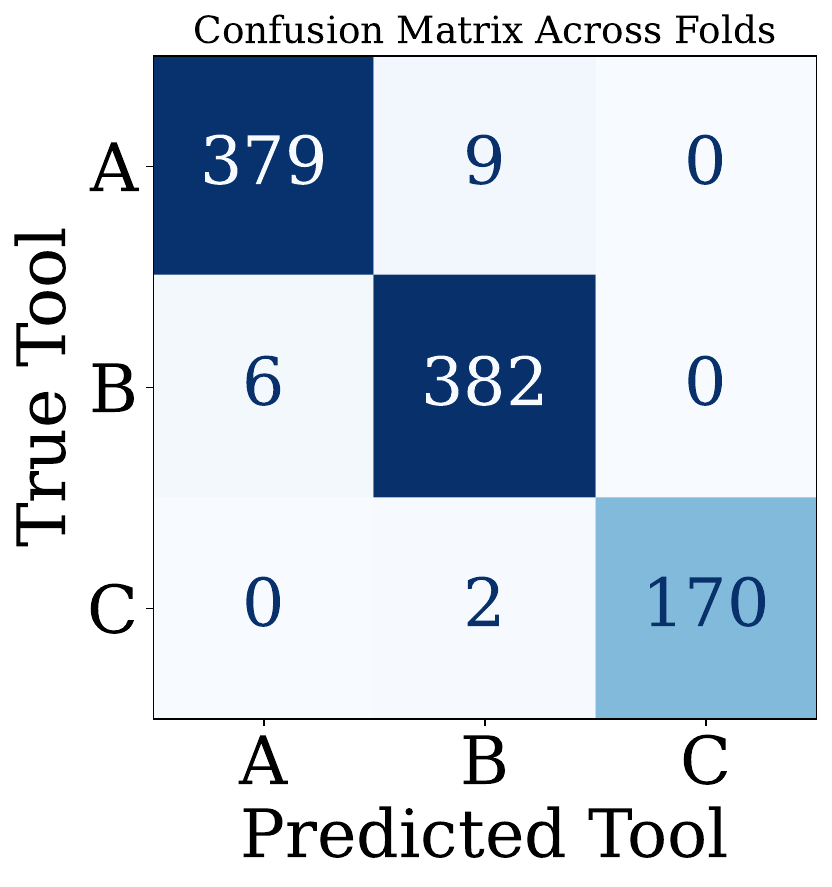} 
        \caption{Bidirectional encoding}
        \label{fig:bidircm}
    \end{subfigure}
    \caption{Confusion matrices of classification results for the SVM, GNN, and HDC models.}
    \label{fig:confusion}
\end{figure}

\begin{figure}
    \centering
     \begin{subfigure}[b]{0.49\linewidth}
        \includegraphics[width=\linewidth]{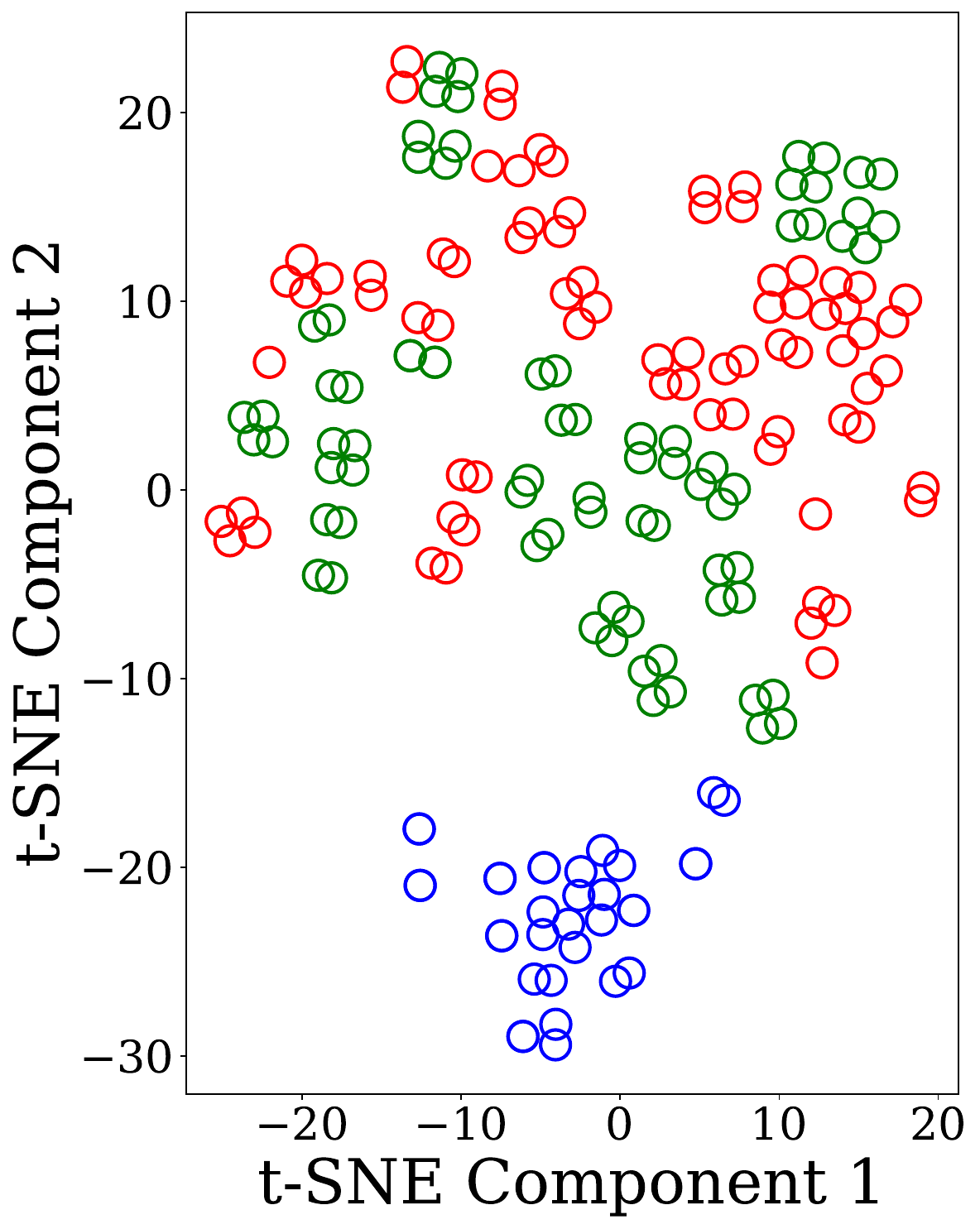}
        \caption{HDC}
    \end{subfigure}
    \begin{subfigure}[b]{0.49\linewidth}
        \includegraphics[width=\linewidth]{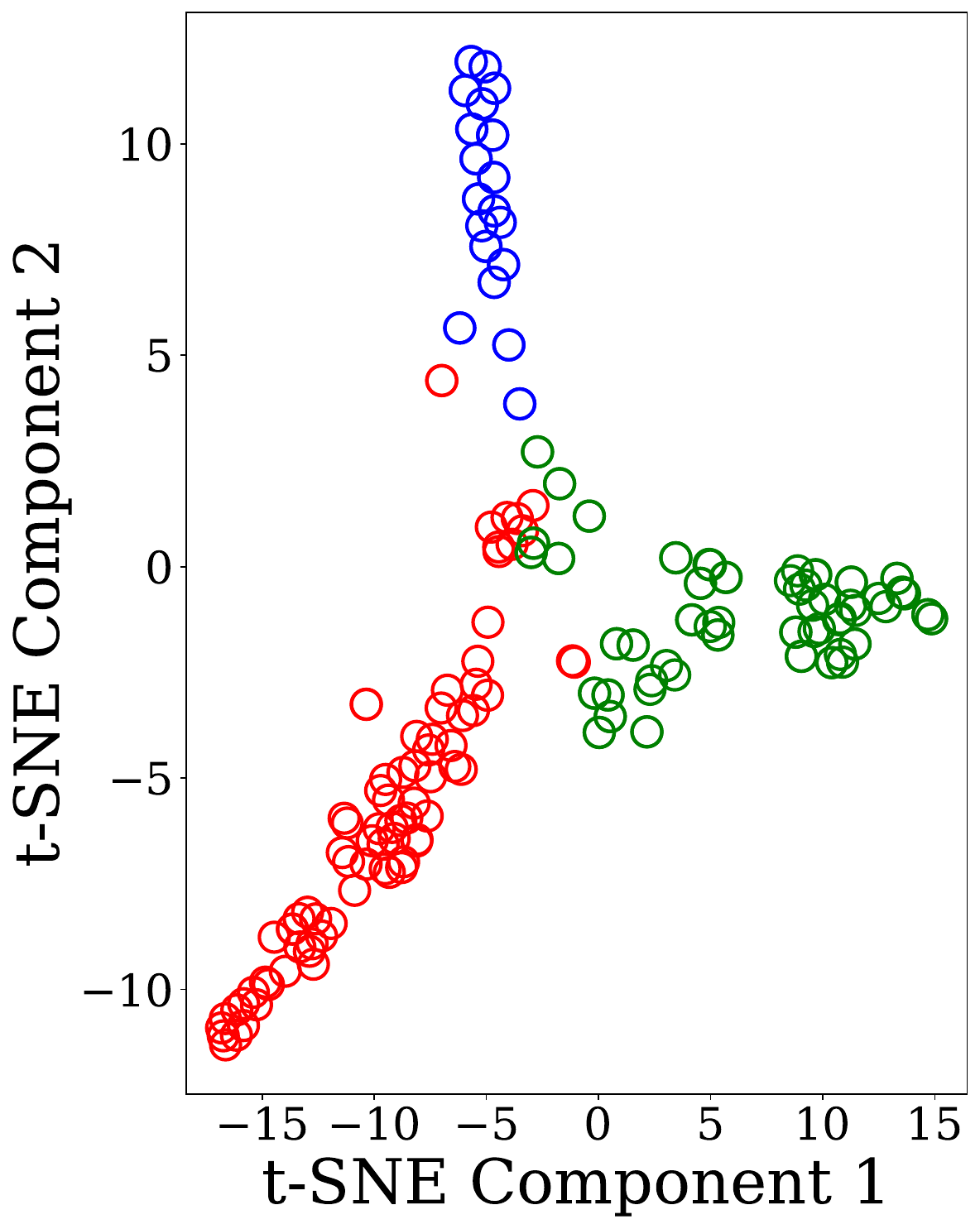}
        \caption{GNN}
    \end{subfigure}
    \caption{Visualization of synthesis tool clusters obtained via t-SNE dimensionality reduction. Red, green, and blue correspond to tools A, B, and C, respectively.}
    \label{fig:tsne}
    \vspace{-1em}
\end{figure}

\begin{figure}
    \centering 
    \includegraphics[width=0.85\linewidth, trim={0 0.3cm 0 0.8cm}, clip]{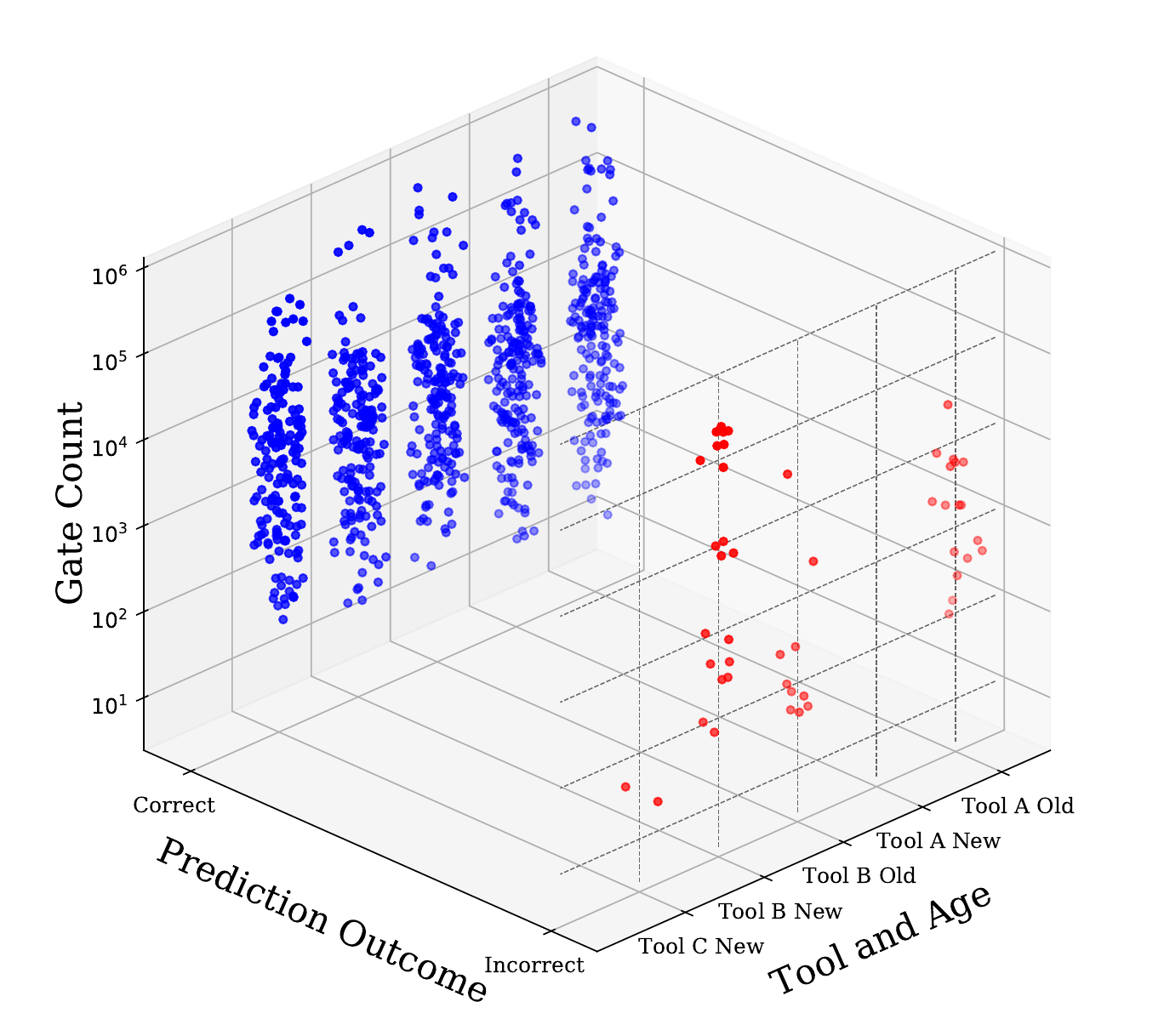}
    \caption{3-D scatter plot of gate counts for netlist predictions, grouped by tool and age configurations. As noted in the text, a disproportionate number of misclassifications occur in extremely small netlists.}
    \label{fig:3dscatter}
    \vspace{-1em}
\end{figure}

\subsection{Classification Performance}

A 5-fold cross validation experiment is used to evaluate the classification performance of the SVM, GNN, and HDC models. For the GNN classifier, the data loader batch size is 32 graphs, the number of hidden channels is 64, and the learning rate is 0.005. For the HDC models, the search depth parameter is set to 3 for ring, star, and bidirectional encoding. The hypervector dimension is set to 2,048. An n-gram length of 2 is used for path encoding. Fig.~\ref{fig:kfold} shows the results for the HDC models. Fig.~\ref{fig:kfoldgnn} shows the results for the SVM and GNN models. The fold predictions are aggregated and displayed as a set of confusion matrices in Fig.~\ref{fig:confusion}.

The SVM model achieves an average $F_1$ score of 57.4\%. The GNN model achieves an average $F_1$ score of 96.4\%, with a maximum fold score of 97.3\%. Among the HDC models, bidirectional encoding (without any revisions) produces the highest $F_1$ score observed across all folds (96.9\%), roughly matching the GNN's highest fold score, and the highest average $F_1$ score among the HDC models (94.8\%). Dampened bidirectional encoding produces the highest fold $F_1$ score (99\%), and the highest average $F_1$ score (98.2\%), across all models. Overall, the bidirectional architecture brings a 5\% improvement over the undirected graph of star encoding (mean $F_1$ of 89.8\%), and the dampening revision results in a subsequent 3.2\% improvement. 

In addition, Fig.~\ref{fig:kfold} displays both variants of bidirectional encoding to highlight the $F_1$ improvement; for the remaining results in this section, ``bidirectional encoding'' will refer to the dampened, revised version, unless explicitly stated otherwise.

\subsection{Dimensionality Reduction}
We choose t-SNE, a nonlinear dimensionality reduction model, to project high-dimensional netlist embeddings into two dimensions, visualizing the netlists as synthesis tool ``clusters.'' Fig.~\ref{fig:tsne} shows the results of t-SNE dimensionality reduction for bidirectional HDC encoding and the GNN embeddings. For both methods, the two commercial tools cluster closely together, while the open-source tool forms a more distinct cluster. However, in HDC encoding, the clusters corresponding to the two commercial tools are mixed together; the GNN embedding separates them more clearly.

\subsection{Conditional Evaluation}

Next, we perform a number of analyses and classification variant tests for the HDC methods, taking advantage of their rapid training time. Fig.~\ref{fig:3dscatter} shows a 3D scatter plot of netlist gate counts from predictions across all 5 folds in bidirectional encoding. The netlists are further categorized by the type of synthesis tool, tool version (old vs. new), and whether the HDC model correctly predicts the synthesis tool. Among all HDC encoding methods, misclassifications do not follow an obvious trend with respect to synthesis tool properties. For bidirectional encoding, a disproportionate number of misclassifications occur in netlists with low gate counts; specifically, 32.3\% of all benchmark netlists are considered small-scale (fewer than 1,000 gates), while 46.9\% of misclassifications fall into this category. Furthermore, for path, ring, and star encoding, the percentages of misclassifications corresponding to small-scale netlists are 32.2\%, 50.7\%, and 63.5\%, respectively. This trend suggests that HDC models (with the exception of path encoding) typically perform better on larger-scale, realistically sized circuits. 

In the conditional evaluation of the netlist database, we select netlists that meet a certain synthesis tool age or clock speed condition, and perform synthesis tool classification using only the filtered netlists. The proposed bidirectional encoding is analyzed along with star encoding, because star encoding is reported as the best-performing HDC encoding method in~\cite{genssler2024CircuitHD}. Table~\ref{tab:confound} shows the precision (P), recall (R), and $F_1$ scores. When comparing conditions of different tool ages, netlists from Tool C are disregarded because only ``new'' Tool C netlists were synthesized; including them would result in imbalanced classes and introduce bias into the results.

Netlists synthesized at a fast clock speed are classified with slightly higher accuracy than netlists synthesized at a slow clock speed for star encoding, though the trend is reversed for bidirectional encoding. Interestingly, when the clock speed variable is held constant, a trend emerges for the synthesis tool age variable, whereby new tool netlists are classified with slightly higher accuracy than old tool netlists. This trend does not appear when considering the age categories alone.

\newcolumntype{Y}{>{\centering\arraybackslash}X}
\newcolumntype{Z}{>{\centering\arraybackslash}X}
\newcolumntype{W}{>{\centering\arraybackslash}X}
\begin{table}
\centering
\caption{Tool-Age Condition Classification (\% Accuracy)}
\begin{tabularx}{\linewidth}{*{2}{Y}*{6}{Z}}
\toprule
    \multirow{2}{*}{\textbf{Age}}
    & \multirow{2}{*}{\textbf{Speed}}
    & \multicolumn{3}{c}{\textbf{Star}} & \multicolumn{3}{c}{\textbf{Bidirectional}} \\
\cmidrule(l){3-5} \cmidrule(l){6-8}
    & & \textbf{P} & \textbf{R} & \bm{$F_1$} & \textbf{P} & \textbf{R} & \bm{$F_1$} \\
\midrule
    Old & -- & 86 & 85 & 85 & 93 & 93 & 92 \\
    New & -- & 86 & 85 & 85 & 96 & 96 & 96 \\
    -- & Fast & 90 & 90 & 90 & 95 & 95 & 95 \\
    -- & Slow & 87 & 87 & 87 & 97 & 97 & 97 \\
    Old & Fast & 85 & 85 & 85 & 93 & 93 & 92 \\
    New & Fast & 88 & 88 & 87 & 95 & 95 & 95 \\
    Old & Slow & 80 & 80 & 80 & 95 & 95 & 95 \\
    New & Slow & 86 & 85 & 85 & 100 & 100 & 100 \\
\bottomrule
\end{tabularx}
\label{tab:confound}
\end{table}

\begin{table}
\centering
\caption{Ablation Classification (\% Accuracy)}
\begin{tabularx}{\linewidth}{*{2}{Y}*{6}{Z}}
\toprule
    \multirow{2}{*}{\textbf{Train}}
    & \multirow{2}{*}{\textbf{Test}}
    & \multicolumn{3}{c}{\textbf{Star}} & \multicolumn{3}{c}{\textbf{Bidirectional}} \\
\cmidrule(l){3-5} \cmidrule(l){6-8}
    & & \textbf{P} & \textbf{R} & \bm{$F_1$} & \textbf{P} & \textbf{R} & \bm{$F_1$} \\
\midrule
    Old & New & 87 & 87 & 87 & 97 & 97 & 97 \\
    New & Old & 85 & 85 & 85 & 96 & 95 & 95 \\
    Slow & Fast & 91 & 90 & 90 & 100 & 100 & 100 \\
    Fast & Slow & 91 & 91 & 91 & 98 & 98 & 98 \\
\bottomrule
\end{tabularx}
\label{tab:ablation}
\end{table}

We further analyze these trends with a series of ablation classification tasks, which split netlists into the training or test set based on their tool age or speed condition. Unlike the conditional evaluation in Table~\ref{tab:confound}, where both the training and test sets are drawn from the same condition, these experiments evaluate the model's ability to generalize across different conditions. Table~\ref{tab:ablation} shows the results. For both star and bidirectional encoding, the accuracy scores are higher when the HDC model is trained on old tool netlists and tested on new tool netlists than in the reverse direction. One possible explanation is that newer tool versions retain many characteristics of the older versions. For synthesis clock speed, no clear trend is observed.

\section{Discussion}

\subsection{GNN and HDC Comparison}

Generally, the GNN and HDC models exhibit a tradeoff between classification performance and computational efficiency. Across the five folds, the GNN model achieves higher classification accuracy than the HDC models without dampening, although the best-performing fold of bidirectional encoding achieves a comparable accuracy. On the other hand, the GNN requires longer data encoding time and more storage than the HDC models~\cite{anonrepo}. Dampened bidirectional encoding achieves a slightly higher average $F_1$ score than the GNN, though their classification performance is generally comparable, with a smaller difference than that between the GNN and the unmodified HDC models.

Another consideration is that the physical RE process used to extract the gate-level netlist from a chip is not guaranteed to be error-free~\cite{torrance2009state}. Due to the inherent redundancy of hypervectors, HDC models are known for their robustness to errors and noise, and hence could perform well despite the presence of incorrect gates or connections in the netlist~\cite{kanerva2009hdc}. Future work could compare the performance of GNN and HDC models on error-injected netlists to test if HDC's error resilience translates to an advantage in a physical RE scenario.

\begin{figure*}[h!]
    \centering  
    \begin{subfigure}[b]{0.33\textwidth}
        \includegraphics[width=\linewidth, trim={1cm 1.5cm 1cm 1cm}, clip]{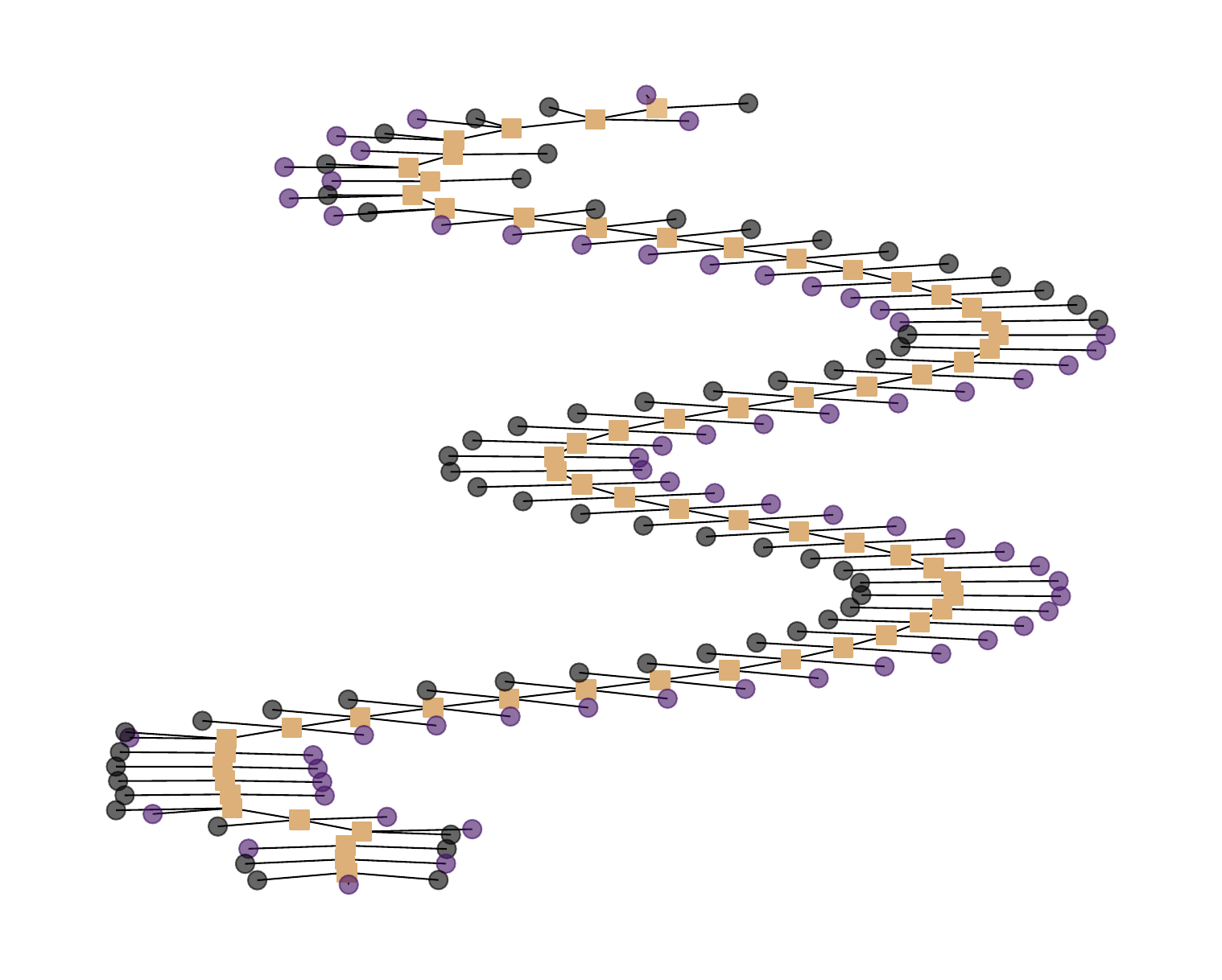}
        \caption{NAND Ladder, Tool A, 1 MHz}
        \label{fig:nandAslow}
    \end{subfigure}
    \hspace{-1em}
    \begin{subfigure}[b]{0.33\textwidth}
        \includegraphics[width=\linewidth, trim={1cm 1.5cm 1cm 1cm}, clip]{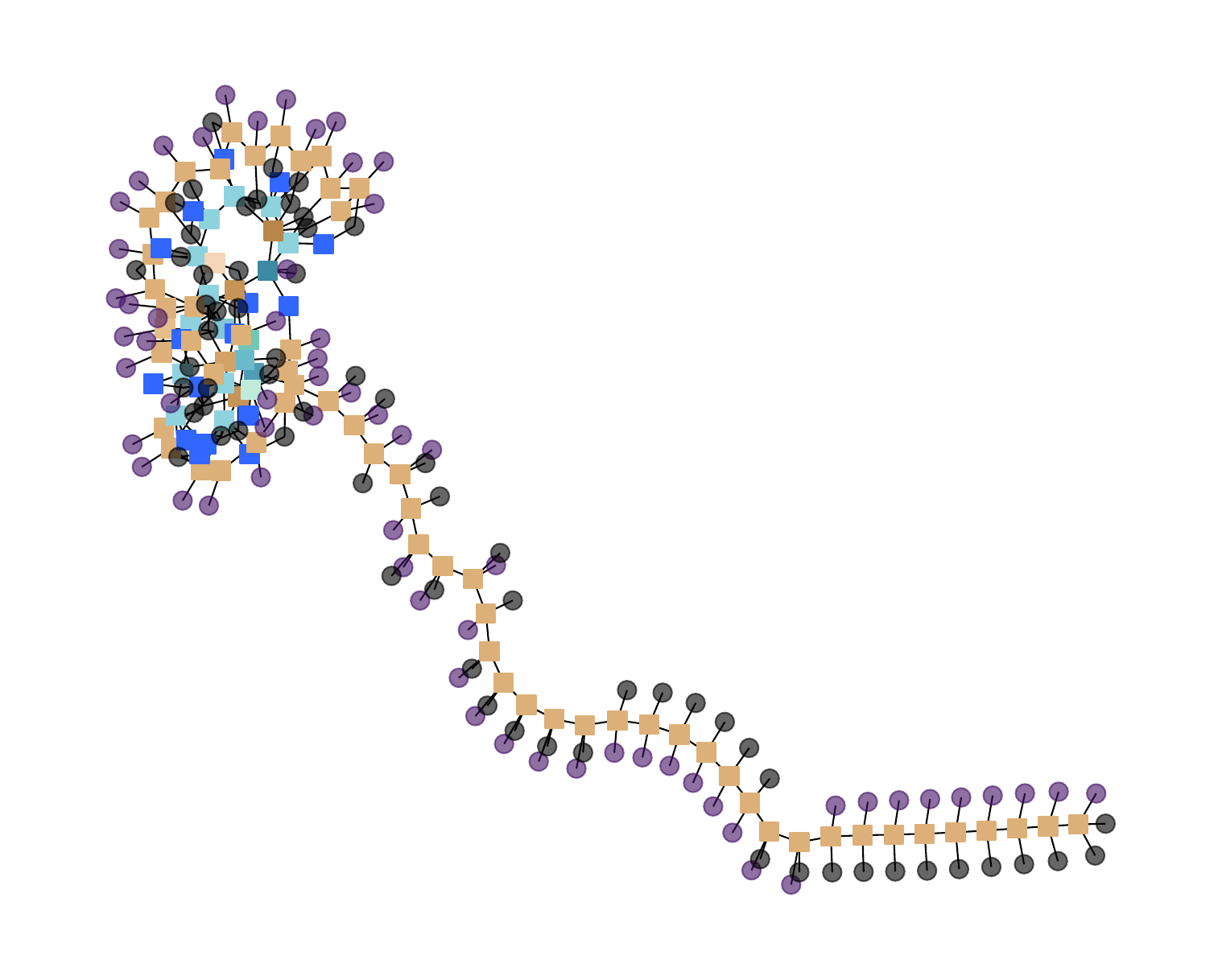}
        \caption{NAND Ladder, Tool A, 1 GHz}
        \label{fig:nandAfast}
    \end{subfigure}
    \hspace{-1em}
    \begin{subfigure}[b]{0.33\textwidth}
        \includegraphics[width=\linewidth, trim={1cm 1.5cm 1cm 1cm}, clip]{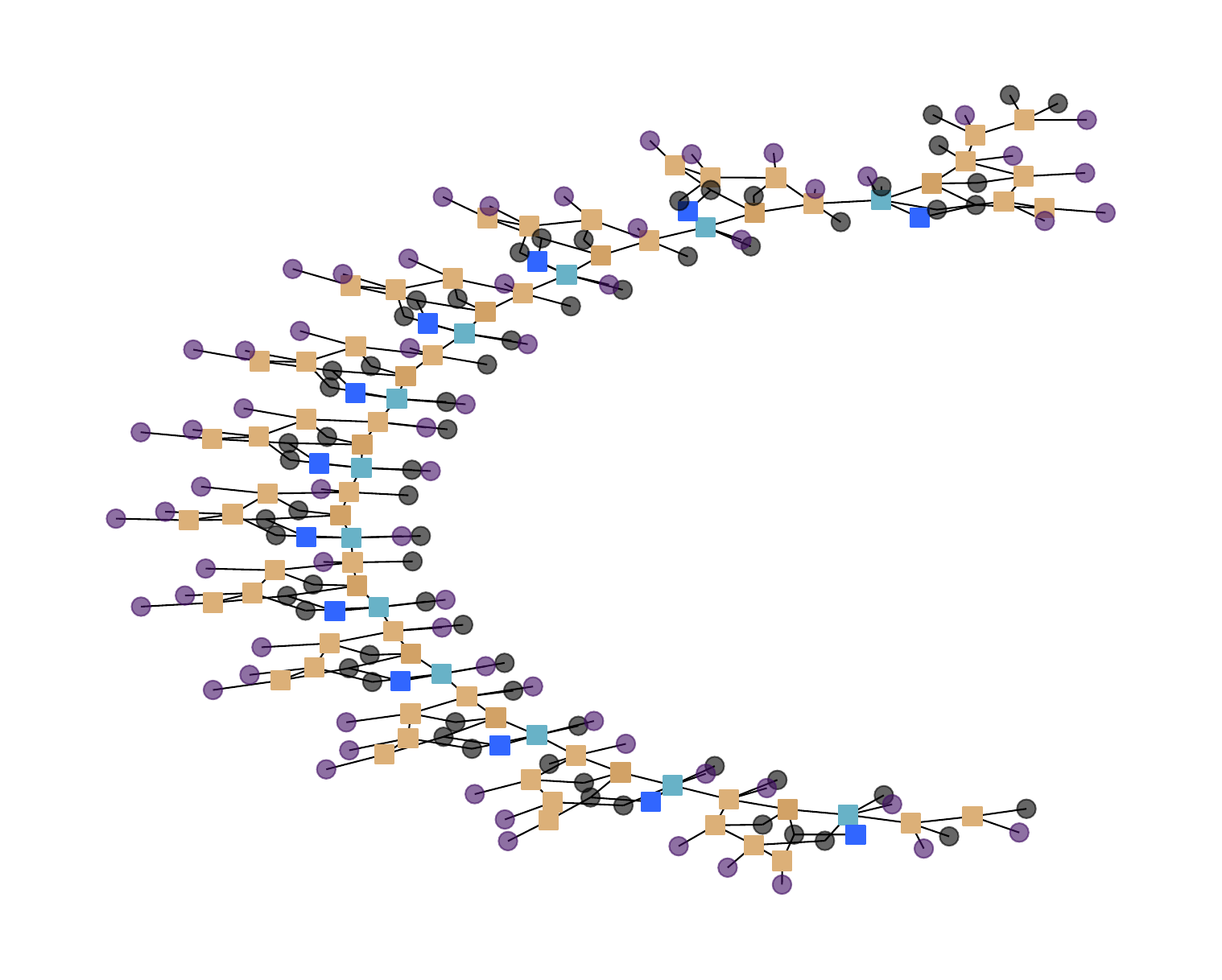}
        \caption{NAND Ladder, Tool B, 1 GHz}
        \label{fig:nandBfast}
    \end{subfigure}
    \begin{subfigure}[b]{0.33\textwidth}
        \includegraphics[width=\linewidth, trim={2cm 3cm 2cm 2cm}, clip]{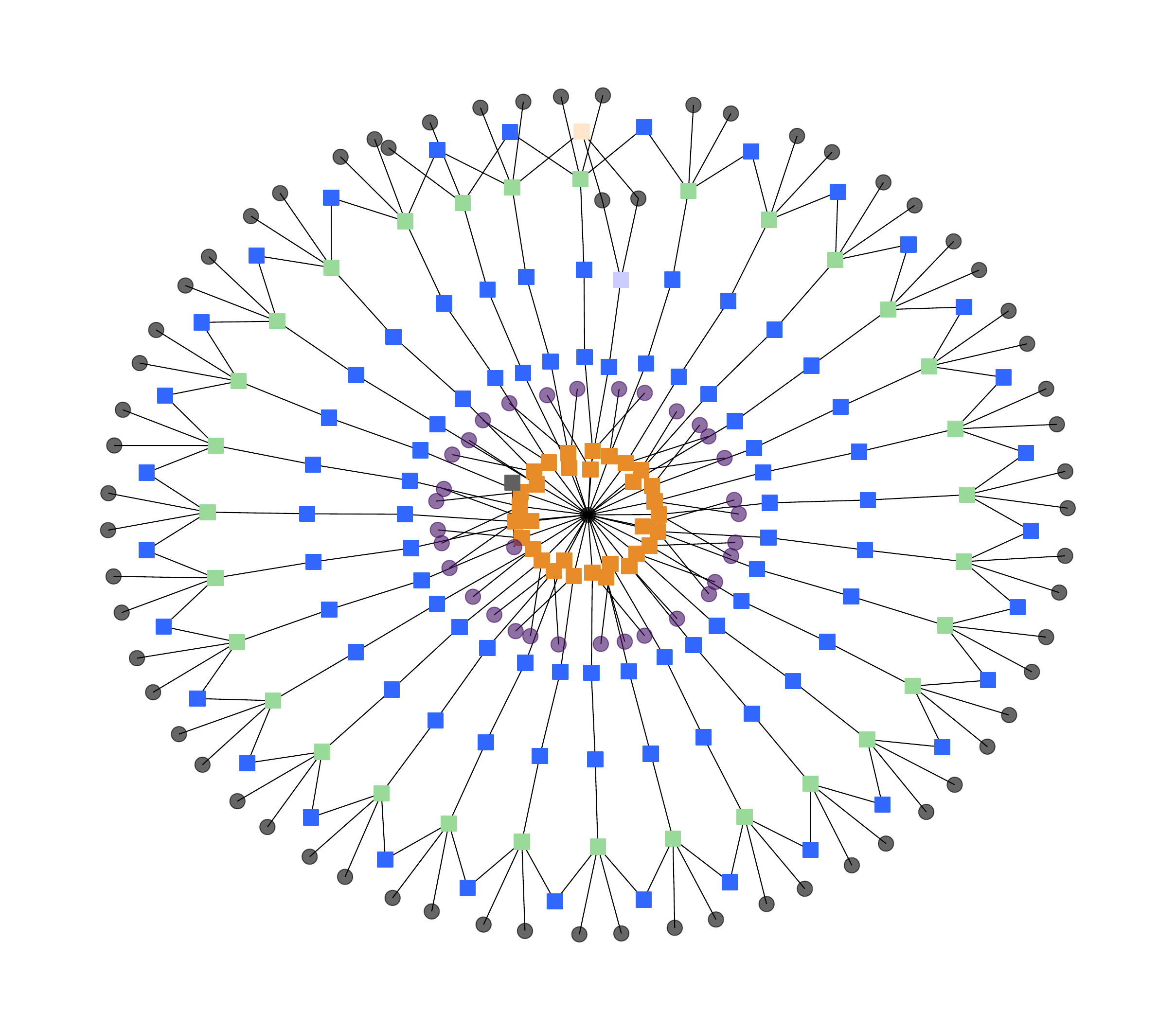}
        \caption{32-bit Adder, Tool B, 1 MHz}
        \label{fig:adderBslow}
    \end{subfigure}
    \hspace{-1em}
    \begin{subfigure}[b]{0.33\textwidth}
        \includegraphics[width=\linewidth, trim={2cm 3cm 2cm 2cm}, clip]{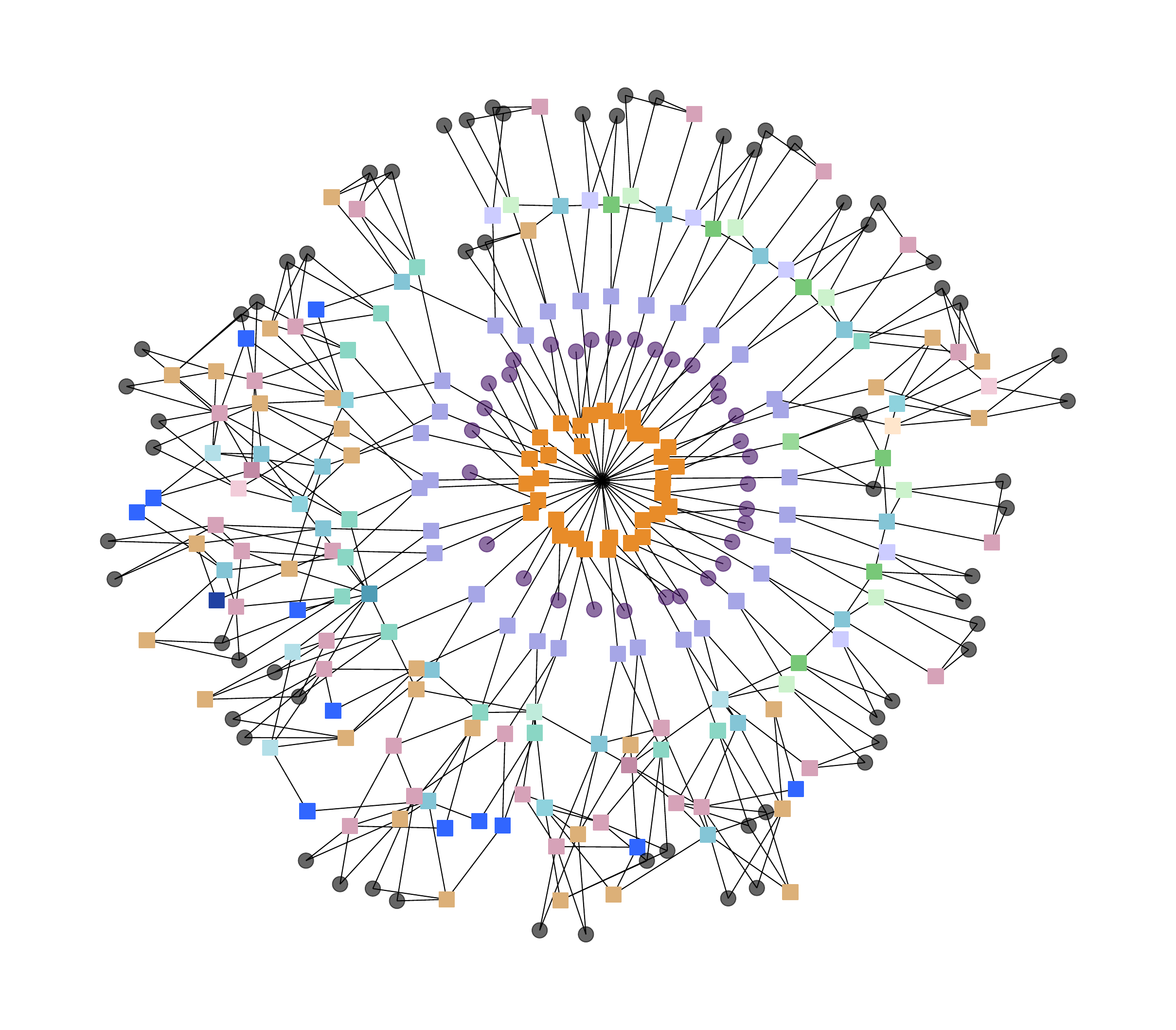}
        \caption{32-bit Adder, Tool A, 2 GHz}
        \label{fig:adderAfast}
    \end{subfigure}
    \hspace{-1em}
    \begin{subfigure}[b]{0.33\textwidth}
        \includegraphics[width=\linewidth, trim={2cm 3cm 2cm 2cm}, clip]{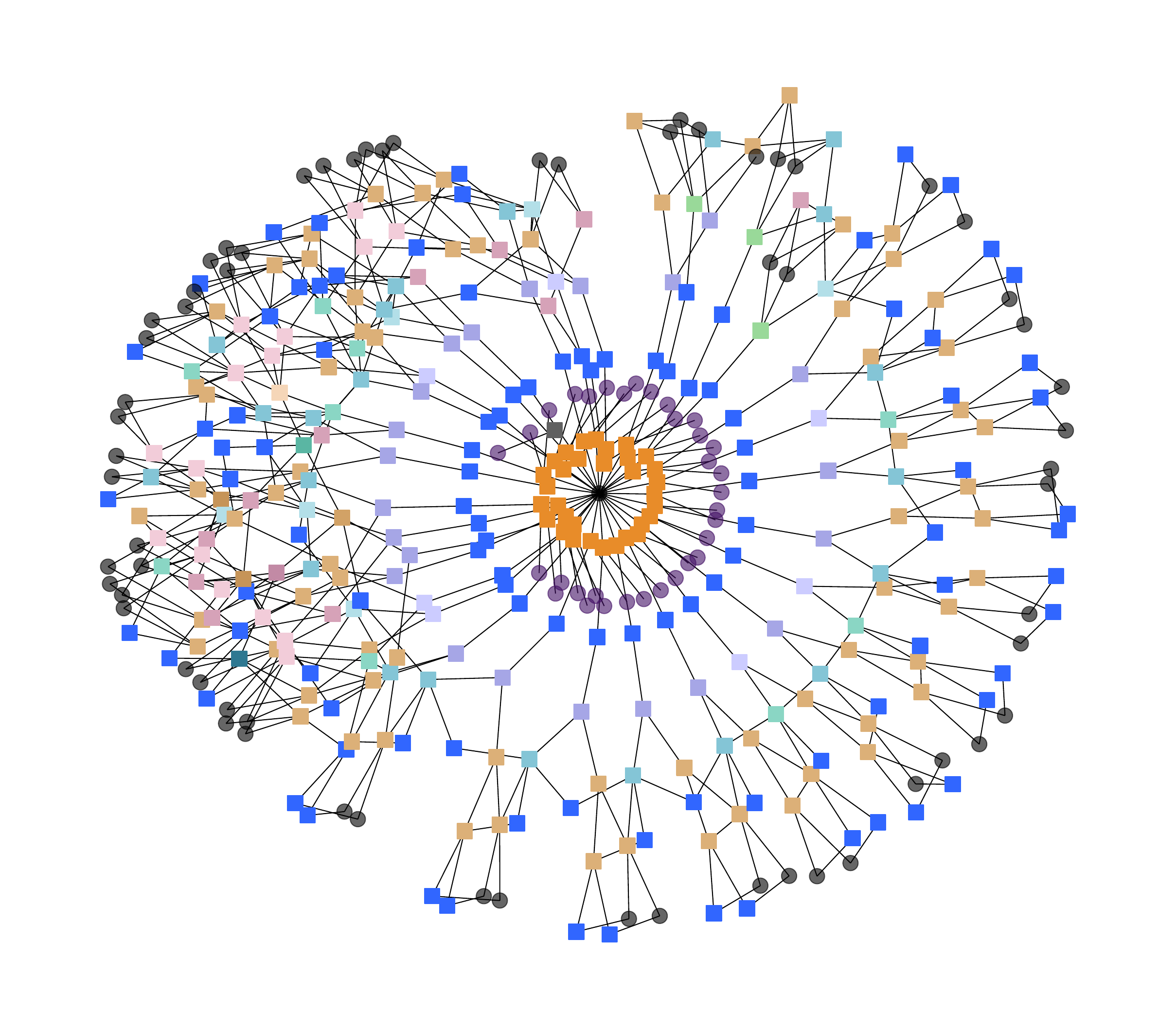}
        \caption{32-bit Adder, Tool B, 2 GHz}
        \label{fig:adderBfast}
    \end{subfigure}
    \begin{subfigure}[b]{0.8\textwidth} 
        \includegraphics[width=1\linewidth, trim={0cm 0.3cm 0cm 0cm}, clip]{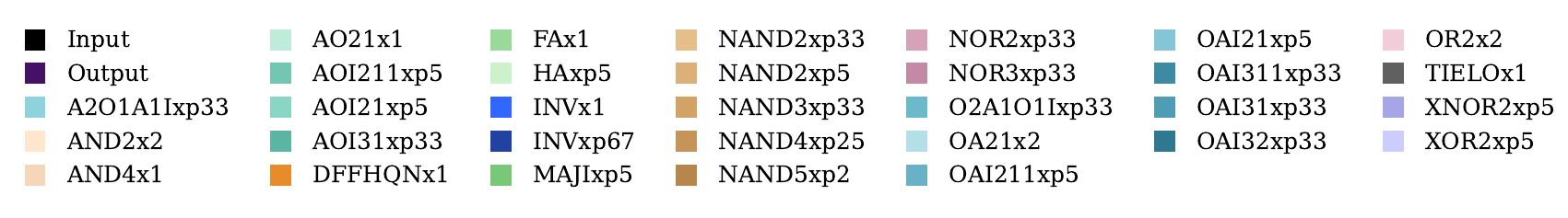}
    \end{subfigure}
    \vspace{-0.5em}
    \caption{Circuit graphs of netlists generated by different synthesis tool configurations, for two common RTL designs: a NAND tree (top row) and a 32-bit adder (bottom row).}
    \vspace{-1em}
    \label{fig:insights}
\end{figure*}

\begin{figure*}[h]
    \centering
     \begin{subfigure}[b]{0.4\textwidth}
        \includegraphics[width=\linewidth, trim={2cm 3cm 2cm 2cm}, clip]{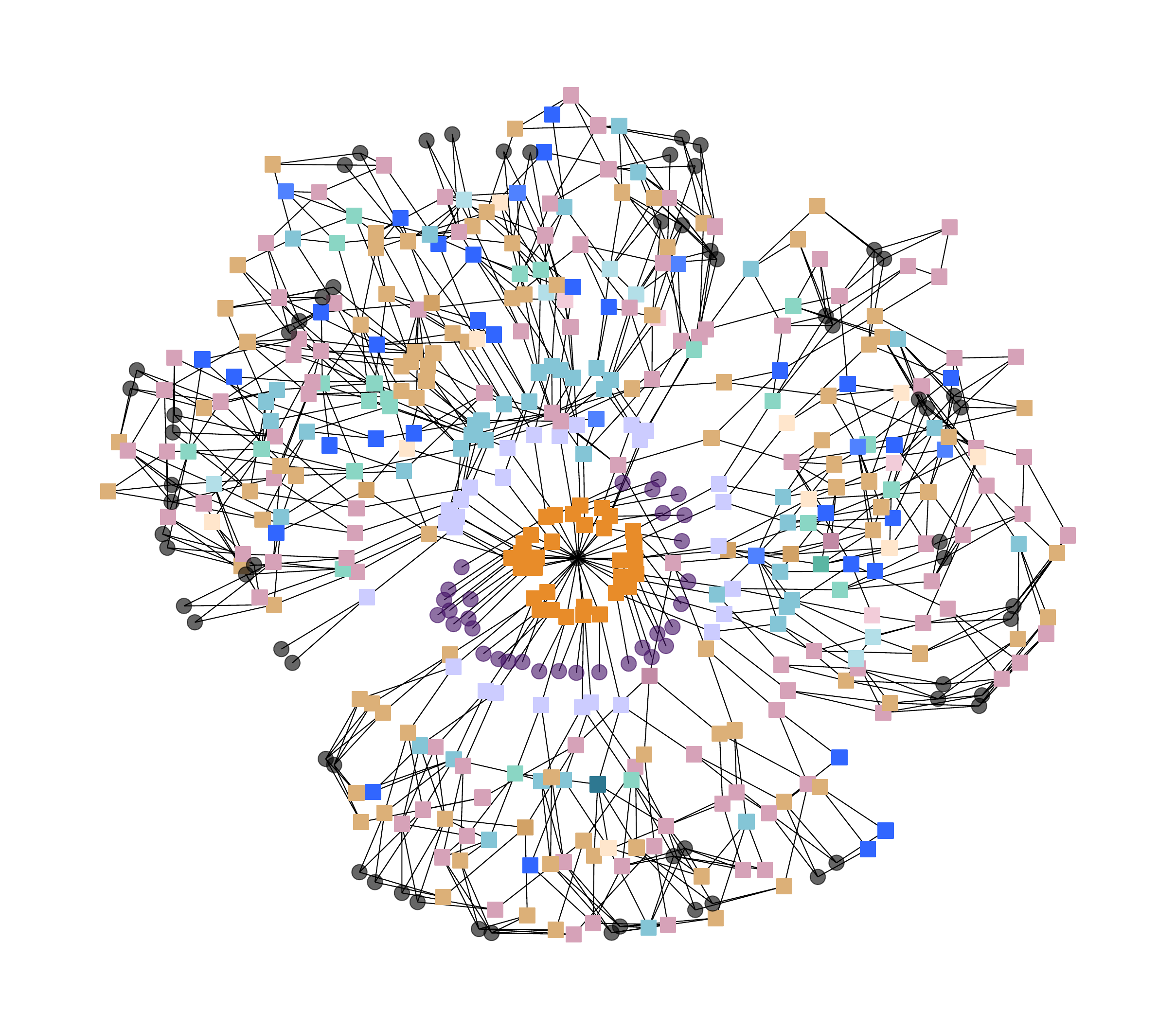}
        \caption{32-bit Adder, Tool A}
    \end{subfigure}
    \begin{subfigure}[b]{0.4\textwidth}
        \includegraphics[width=\linewidth, trim={2cm 3cm 2cm 2cm}, clip]{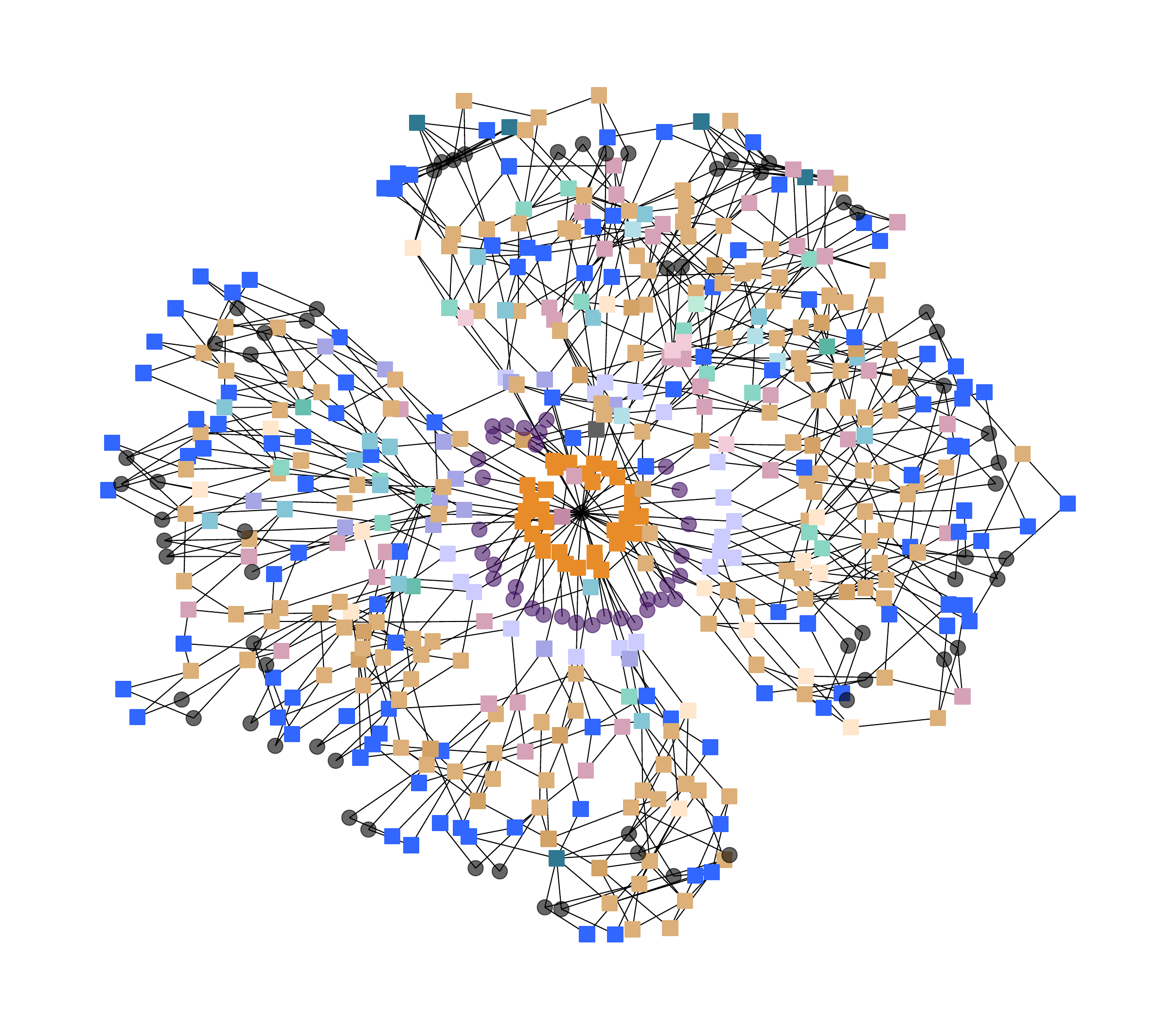}
        \caption{32-bit Adder, Tool B}
    \end{subfigure}
    \caption{Circuit graphs of 32-bit adder netlists generated with the TSMC65 library.}
    \label{fig:tsmc}
\end{figure*}

\subsection{Netlist RE Insights}
\label{sec:insights}

Though the results show successful synthesis tool classification by the HDC and GNN models, it remains unclear which characteristics of synthesized netlists enable the models to distinguish different synthesis tools. Consequently, the following discussion provides more insight into the features and patterns that the ML models could be learning. We devise two basic RTL designs, synthesize them with Tools A and B at increasing clock speeds (ranging from 1 MHz to 2 GHz), and plot the circuit graphs of selected netlists using the Kamada-Kawai algorithm~\cite{kamada1989graph}. The resulting graphs are shown in Fig.~\ref{fig:insights}. At the slowest synthesis clock speed (1 MHz), the resulting netlists are so similar that either Tool A or Tool B's netlist is shown, as indicated in (a) and (d) of the figure; it is unnecessary to display both netlists. The source Verilog files for the two designs are available at~\cite{anonrepo}.

The first design is a NAND ladder. Its input and output are a 64-bit and a 65-bit array, respectively. The NAND of the first two input bits drives the first output bit, and each successive output bit is the NAND of its corresponding input bit and the previous NAND gate output. We implement the NAND tree in structural Verilog. The rationale behind this recursive, ladder-like structure is that it is PPA-optimized by construction, which is intended to lead the synthesis tool to preserve the main body of combinational logic, with as few optimizations as possible. The second RTL design is a 32-bit adder, written as a single line of behavioral Verilog. The goal of this design is to leave room for the synthesis tools to apply arithmetic operator inference and optimizations.

In the top row of Fig.~\ref{fig:insights}, the graphs of representative NAND tree netlists are displayed. Fig.~\ref{fig:nandAslow} shows the expected chain of NAND gates, with each input-output bit pair connected by a NAND gate. At a high clock speed (1 GHz), the synthesis tools begin applying optimizations. For Tool A (Fig.~\ref{fig:nandAfast}), a diverse assortment of inverters and complex gates appears in the fan-in cones of three output bits (indices 40, 46, and 63), connecting them to multiple lower-order input bits. For Tool B (Fig.~\ref{fig:nandBfast}), we observe a periodic structure of four NAND gates, followed by a short chain of an inverter, a NAND gate, and an OAI gate; this chain connects the first four input bits in the sequence to the fifth output bit. The indices of the optimized output bits can be expressed as $5n + 1$. 

In the bottom row of Fig.~\ref{fig:insights}, the graphs of representative 32-bit adders are shown. At a slow clock speed (Fig.~\ref{fig:adderBslow}), the synthesis tool implements a ripple-carry adder, as indicated by the ring of full adder instances, and the carry chain linking them together. At a higher clock speed (2 GHz), both Tools A and B implement a carry-lookahead adder to meet the timing constraints (Figs.~\ref{fig:adderAfast} and~\ref{fig:adderBfast}), as indicated by the dense mass of complex gates occupying nearly half the graph, which likely results from the increasing complexity of propagate and generate signals. Considerable differences in gate type selection and organization remain between the two tools. 

In summary, distinctive structural patterns emerge in netlists generated by different synthesis tools. These complicated, diverse patterns are difficult to capture with human-devised heuristics; however, GNN and HDC methods can leverage these patterns to identify the synthesis tool. In addition, at higher synthesis clock speeds, the tools perform increasingly intricate optimizations to meet the timing constraints. These optimization strategies are likely to be more specialized and vendor-specific, which could explain the higher classification performance for netlists generated at a fast clock speed compared to those generated at a slow clock speed, as shown in Table~\ref{tab:confound}.

\subsection{Cross-Library Performance}

\vspace{-0.1em}

To evaluate the extent to which \textsc{RESynth} captures synthesis tool-specific characteristics instead of standard cell library artifacts, we conduct a pilot cross-library experiment. The 32-bit adder from Section~\ref{sec:insights} is resynthesized using a commercial 65 nm standard cell library (TSMC65), at a clock speed of 2 GHz. The circuit graphs of the resulting netlists (Fig.~\ref{fig:tsmc}) show that, even across different standard cell libraries, netlists generated by the same synthesis tool share similar structural properties. We observe that netlists synthesized using TSMC65 tend to have a higher degree of optimization than netlists synthesized at a comparable clock speed using the ASAP7 library, likely due to the rich library composition (ASAP7 has~170 gates, and TSMC65 has~850). A common trend is that Tool B tends to concentrate its logic into two clusters, separated by the diameter line, while Tool A preserves a radial graph structure with three apertures at roughly equidistant angles. Though real-world designs are far more complex than the adder in this experiment, the example shows that Tools A and B can produce consistent, distinctive structural patterns, even across different libraries. 

\subsection{Physical Synthesis Effects}

So far, the discussion surrounding \textsc{RESynth} has concentrated on the earlier stages of IC design, when RTL is translated to a netlist. In later stages of the IC design flow, physical design is used to perform floorplanning, placement, clock tree synthesis, and routing, along with optimizations for area, power, and timing. This process yields a finalized gate-level netlist, which is typically similar to the netlist produced by logic synthesis. Physical design, in a general sense, performs only limited logic restructuring that will largely preserve the decisions of logic inference and implementation characteristics from logic synthesis. Additional buffers or clock tree structures may be inserted, cells resized or replaced, and localized changes made to circuit topology, but the original set of gates and wires, or logical structure, remains largely unchanged.

Nonetheless, the post-layout netlist is a significantly closer representation of the chip acquired from physical RE than the blinded netlists of the previous experiment, and it is possible the effects of physical design on the netlist could impede or improve an RE technique's accuracy. However, many existing logical RE techniques assume the input is a ``pristine'' netlist taken directly from logic synthesis, leaving a research gap.

\begin{table}[h]
\centering
\caption{Comparison of Pre- and Post-Layout Cell Counts}
\footnotesize
\setlength{\tabcolsep}{2pt}
\begin{tabularx}{\linewidth}{l c *{5}{Z}}
\toprule
    \multirow{2}{*}{\textbf{Design}}
    & \multirow{2}{*}{\textbf{Tool}}
    & \multicolumn{2}{c}{\textbf{Buffer Count}}
    & \multicolumn{3}{c}{\textbf{Total Cell Count}} \\
\cmidrule(lr){3-4} \cmidrule(lr){5-7}
    & & \textbf{Pre} & \textbf{Post}
      & \textbf{Pre} & \textbf{Post} & \bm{$\Delta$\%} \\
\midrule
    \multirow{2}{*}{RS\_dec}
    & A & 7 & 230 & 20438 & 20667 & +1.1 \\
    & B & 1349 & 313 & 36103 & 26320 & -27.1 \\
\midrule
    \multirow{2}{*}{eth\_mac}
    & A & 6 & 473 & 32661 & 33319 & +2.0 \\
    & B & 2544 & 771 & 35512 & 33532 & -5.6 \\
\midrule
    \multirow{2}{*}{jpegencode}
    & A & 3315 & 2572 & 224793 & 221526 & -1.5 \\
    & B & 8809 & 7017 & 401939 & 410637 & +2.2 \\
\midrule
    \multirow{2}{*}{keccak}
    & A & 10 & 701 & 29116 & 29939 & +2.8 \\
    & B & 355 & 984 & 20932 & 21807 & +4.2 \\
\midrule
    \multirow{2}{*}{mips32r1}
    & A & 50 & 409 & 18206 & 18594 & +2.1 \\
    & B & 848 & 2031 & 23979 & 28739 & +19.9 \\
\midrule
    \multirow{2}{*}{or1200\_hp}
    & A & 10684 & 14090 & 923601 & 931460 & +0.9 \\
    & B & 90379 & 21210 & 1008911 & 943062 & -6.5 \\
\midrule
    \multirow{2}{*}{othello}
    & A & 3 & 320 & 18686 & 19015 & +1.8 \\
    & B & 946 & 526 & 24347 & 22852 & -6.1 \\
\midrule
    \multirow{2}{*}{riscv\_ss\_32}
    & A & 1077 & 3284 & 64158 & 68435 & +6.7 \\
    & B & 3254 & 4835 & 77853 & 79742 & +2.4 \\
\midrule
    \multirow{2}{*}{xge\_mac}
    & A & 2 & 573 & 60224 & 61331 & +1.8 \\
    & B & 9331 & 1820 & 71770 & 62033 & -13.6 \\
\bottomrule
\end{tabularx}
\label{tab:layoutcomp}
\end{table}

To investigate whether synthesis tool identification is affected by post-layout netlists, we conduct a classification experiment on a sample of netlists generated after physical design. The netlist sample consists of the 9 largest designs in the database \emph{that were classified correctly for every possible configuration} of synthesis tool, age, and speed; for each design, the Tool A and Tool B netlists corresponding to the ``new, fast'' tool age-speed configuration are selected, leading to a total of 18 netlists in the sample. Table~\ref{tab:layoutcomp} compares the buffer and gate counts for the pre- and post-layout netlists. The most notable changes are the increased numbers of clock tree buffers and inverters, the insertion of tie cells, and the replacement of logic gates with stronger drive strength variants.

\begin{figure}
\centering
\begin{tikzpicture}
\begin{axis}[
    ybar,
    axis on top,
    ymin=30,
    ymax=105,
    ytick distance=10,
    xmin=0,
    xtick={1,5},
    xticklabels={Case 1, Case 2},
    xtick style={draw=none},
    font=\small,
    x= 0.65 cm,
    width=\columnwidth,
    nodes near coords,
    every node near coord/.append style={anchor=south, yshift=-12pt, color=black},
    enlarge x limits=0.25,
    bar shift=0pt,
    bar width=16pt,
    height=5cm,
    ylabel={Accuracy (\%)},
    xlabel={Post-Layout Classification Cases},
    xlabel style={yshift=-3pt},
    ylabel style={yshift=-8pt},
    legend style={at={(1.22,0.7)}, anchor=north, legend columns=1},
    legend image post style={xscale=0.5, yscale=1.5},
]

\addplot+[fill=mutedSVM!70, area legend, draw=mutedSVM!70!black] coordinates {(0,50) (4,50)};
\addplot+[fill=mutedGNN!70, area legend, draw=mutedGNN!70!black] coordinates {(1,72) (5,67)};
\addplot+[fill=mutedDampened!70, area legend, draw=mutedDampened!70!black] coordinates {(2,100) (6,100)};

\legend{SVM, GNN, Bidirectional}
\end{axis}
\end{tikzpicture}
\caption{Post-layout netlist classification accuracy.}
\label{fig:postlayout}
\vspace{-1em}
\end{figure}
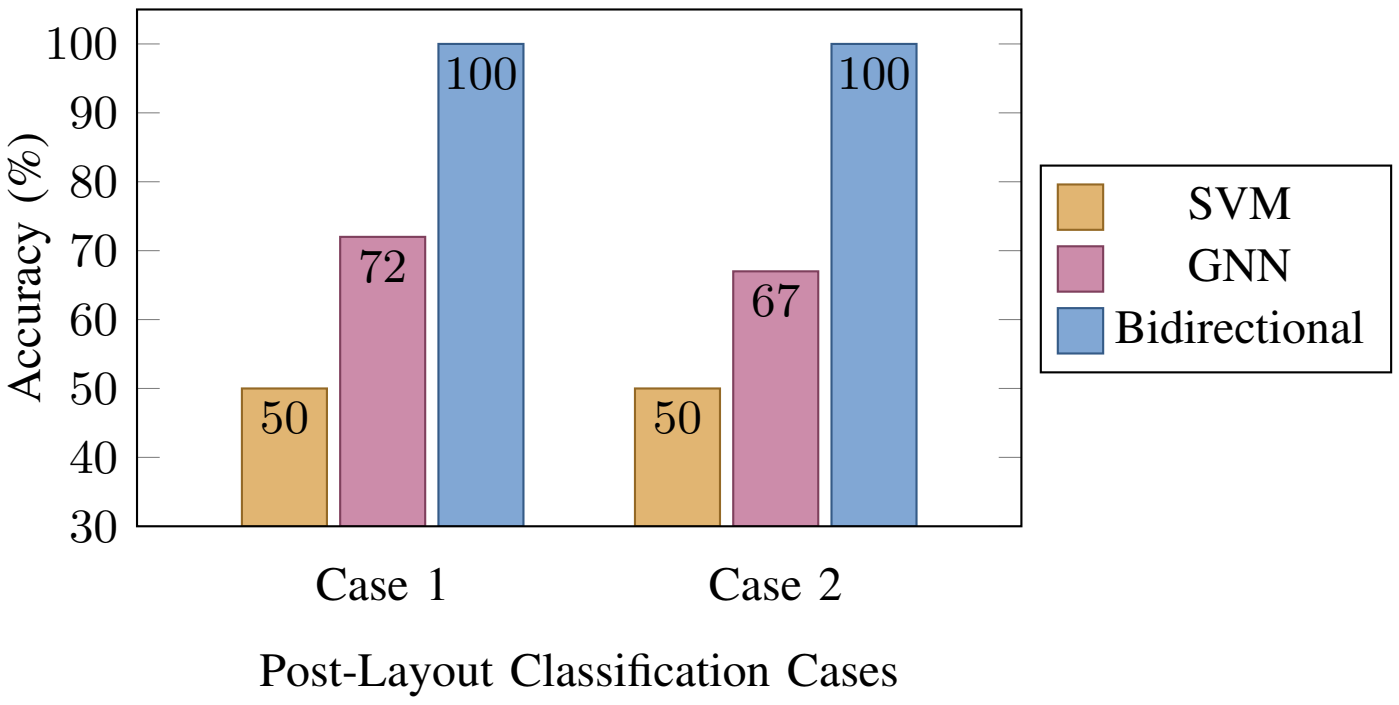

\newcommand{\netlistSampleSize}{94}
In addition, the SVM, GNN, and bidirectional encoding models are retrained in two experimental settings; both settings use the netlist sample as the test set but differ in the composition of their training sets. In the first case, the training set consists of all \netlistNum~netlists in the \textsc{RESynth} database. In the second case, the training set excludes all netlists derived from any of the designs in the post-layout netlist sample; removing this group of \netlistSampleSize~netlists results in a total of \number\numexpr\netlistNum-\netlistSampleSize\relax~netlists in the training set. The second case eliminates the possibility of data leakage. The results of the classification experiments are shown in Fig.~\ref{fig:postlayout}.

Despite the comparable performance of the GNN and bidirectional HDC models in previous classification experiments, their results diverge noticeably for post-layout netlist classification. Bidirectional encoding's high classification accuracy gives credence to the notion that HDC models are more resilient to unexpected fluctuations or variations within the input data. On the other hand, the GNN and SVM models experience sharp declines in synthesis tool classification accuracy. Interestingly, the SVM model labels all netlists as Tool A, leading to a 50\% accuracy; no such trend exists for the GNN model. 

The SVM's low accuracy may again be attributed to the limited generalizability of gate type information alone for synthesis tool RE. For the GNN, it is possible that the model overfitted on certain configurations of gate types; the sudden introduction of new buffer and tie cells from physical design may have caused the model to deviate significantly from its pre-existing, learned representations of the gate types corresponding to certain synthesis tools.

In summary, this pilot study indicates \textsc{RESynth} is resilient to physical design modifications and demonstrates its viability for real-world RE scenarios. We recommend that future studies enhance \textsc{RESynth} or \textsc{RESynth}-like tools with a more thorough understanding of post-layout netlists. Future research could also re-evaluate the performance of established logical RE techniques on post-layout netlists, an evaluation scenario that is largely unexplored in the literature.

\subsection{Practical Deployment} 

Dual-use concerns are frequently associated with RE.  However, \textsc{RESynth} reveals only the identity of the synthesis tool used to generate a netlist and does not reveal its proprietary optimization techniques or strategies. This characteristic reduces the potential for competitive misuse by EDA vendors. Moreover, \textsc{RESynth} is intended as a defensive measure to assist government agencies in export-control
enforcement and EDA vendors in investigating the unauthorized use of proprietary synthesis tools. Such investigations can support infringement lawsuits and help
vendors avoid penalties associated with export violations.

A hypothetical use case for \textsc{RESynth} is as follows: military-linked chip design companies in countries subject to export restrictions could establish satellite offices in unsanctioned regions, where access to EDA tools is relatively eased, while continuing to develop chips intended for restricted military applications. In this scenario, a defender could apply \textsc{RESynth} to determine whether a recovered design from the restricted company exhibits traits consistent with a known commercial synthesis tool. Specifically, export control agencies could perform physical RE through a national lab, and then employ \textsc{RESynth} to provide supporting evidence for an export control investigation and potential litigation.

This use case underscores the practical importance of \textsc{RESynth} for hardware security. Nevertheless, possible classification errors should also be considered, particularly when the results are used to support legal proceedings. For example, if a government agency incorrectly determines that a company has violated export controls based on a false positive, the company could face considerable fines, as well as a loss of investor and consumer confidence. The high $F_1$ scores achieved by the GNN and HDC models (as detailed in Section~\ref{sec:results}) demonstrate the strong classification performance of \textsc{RESynth}, making this situation highly improbable, although additional validation would be beneficial. For practical deployment, a government agency could further enhance classification reliability by developing customized, in-house versions of \textsc{RESynth} that leverage larger collections of industry-scale ICs to supplement the open-source database used in this study.

\section{Conclusion}

In closing, detecting unauthorized use of EDA software is a complex yet crucial problem. While the field of logical RE has undergone rapid advancement, \emph{no prior logical RE technique has focused on reverse engineering the synthesis tool} used to create a gate-level netlist. To address this gap, we compiled a database of \designNum~RTL designs and their corresponding gate-level netlists, developed a netlist blinding tool, and built GNN and HDC-based classification methods for synthesis tool RE. The experimental results demonstrate the effectiveness of the proposed methods in identifying synthesis tools from gate-level netlists. 

This work also motivates several promising avenues of research. One direction is to extend synthesis tool RE to previously unseen synthesis tools, potentially through unsupervised learning approaches. Another direction is to investigate explainability techniques to gain further insight into the netlist features learned by the models. Additionally, we plan to maintain and expand the extensively labeled netlist database developed for this study to support further advances in hardware security and serve as a useful resource for the research community. Overall, \textsc{REsynth} establishes a foundation for synthesis tool provenance analysis and opens new opportunities for applying logical RE to hardware security.

\bibliographystyle{IEEEtran}
\bibliography{references}

@misc{chipsact2022,
  author={{117th United States Congress}},
  title={Public Law 117-167 -- {CHIPS Act} of 2022}, 
  year={2022},
  month={August},
  howpublished="\url{https://www.govinfo.gov/content/pkg/PLAW-117publ167/pdf/PLAW-117publ167.pdf}"
}

@misc{facts2022,
author={{White House}},
title={{FACT SHEET: CHIPS and Science Act Will Lower Costs, Create Jobs, Strengthen Supply Chains, and Counter China}},
year=2022,
month=aug,
note={Available at \url{https://www.whitehouse.gov/briefing-room/statements-releases/2022/08/09/}}
}

@misc{ASML2023ExportControl,
  author       = {{ASML}},
  title        = {Statement Regarding Export Control Regulations Dutch Government},
  howpublished = {\url{https://www.asml.com/news/press-releases/2023/statement-regarding-export-control-regulations-dutch-government}},
  year         = {2023},
  month        = jun # "~30",
  note         = {Accessed: 2025-09-27}
}

@misc{asml2019,
  author       = {{Reuters}},
  title        = {Trump administration pressed Dutch hard to cancel China chip-equipment sale - sources},
  howpublished = {\url{https://www.reuters.com/article/world/uk/trump-administration-pressed-dutch-hard-to-cancel-china-chip-equipment-sale-so-idUSKBN1Z50H4/}},
  year         = {2020},
  month        = jan # "~6",
  note         = {Accessed: 2025-09-27}
}

@article{USrestrictsEDA,
  author       = {Pablo Valerio},
  title        = {{U.S.} Restricts EDA Software Sales to China},
  journal      = {EE Times},
  year         = {2025},
  month        = may # "~30",
  note         = {Accessed: 2025-09-27},
  url          = {https://www.eetimes.com/u-s-restricts-eda-software-sales-to-china/}
}

@misc{mcelvain2001methods,
    author = {McElvain, Kenneth},
    title = {Methods and apparatuses for automatic extraction of finite state machines},
    year = {2001},
    note = {{U.S. Patent 6,182,268}}
}

@inproceedings{shi2010efficient,
  author={Shi, Yiqiong and Ting, Chan Wai and Gwee, Bah-Hwee and Ren, Ye},
  booktitle={Proceedings of 2010 IEEE International Symposium on Circuits and Systems}, 
  title={A highly efficient method for extracting {FSMs} from flattened gate-level netlist}, 
  year={2010},
  volume={},
  number={},
  pages={2610-2613},
  address={Paris, France},
  doi={10.1109/ISCAS.2010.5537093}}

@inproceedings{li2012behavioral,
  author={Li, Wenchao and Wasson, Zach and Seshia, Sanjit A.},
  booktitle={2012 IEEE International Symposium on Hardware-Oriented Security and Trust}, 
  title={Reverse engineering circuits using behavioral pattern mining}, 
  year={2012},
  volume={},
  number={},
  pages={83-88},
  address={San Francisco, CA, USA},
  doi={10.1109/HST.2012.6224325}}

@inproceedings{li2013wordrev,
  author={Li, Wenchao and Gascon, Adria and Subramanyan, Pramod and Tan, Wei Yang and Tiwari, Ashish and Malik, Sharad and Shankar, Natarajan and Seshia, Sanjit A.},
  booktitle={2013 IEEE International Symposium on Hardware-Oriented Security and Trust (HOST)}, 
  title={{WordRev}: Finding word-level structures in a sea of bit-level gates}, 
  year={2013},
  volume={},
  number={},
  pages={67-74},
  address={Austin, TX, USA},
  doi={10.1109/HST.2013.6581568}}

@article{subramanyan2014structfunct,
  author={Subramanyan, Pramod and Tsiskaridze, Nestan and Li, Wenchao and Gascón, Adrià and Tan, Wei Yang and Tiwari, Ashish and Shankar, Natarajan and Seshia, Sanjit A. and Malik, Sharad},
  journal={IEEE Transactions on Emerging Topics in Computing}, 
  title={Reverse Engineering Digital Circuits Using Structural and Functional Analyses}, 
  year={2014},
  volume={2},
  number={1},
  pages={63-80},
  doi={10.1109/TETC.2013.2294918}}

@inproceedings{soeken2015simulation,
  author={Soeken, Mathias and Sterin, Baruch and Drechsler, Rolf and Brayton, Robert},
  booktitle={2015 Formal Methods in Computer-Aided Design (FMCAD)}, 
  title={Simulation graphs for reverse engineering}, 
  year={2015},
  volume={},
  number={},
  pages={152-159},
  address={Austin, TX, USA},
  doi={10.1109/FMCAD.2015.7542265}}

@inproceedings{meade2016relic,
  author={Meade, Travis and Jin, Yier and Tehranipoor, Mark and Zhang, Shaojie},
  booktitle={2016 IEEE International Symposium on Circuits and Systems (ISCAS)}, 
  title={Gate-level netlist reverse engineering for hardware security: Control logic register identification}, 
  year={2016},
  volume={},
  number={},
  address={Montreal, QC, Canada},
  pages={1334-1337},
  doi={10.1109/ISCAS.2016.7527495}}

@inproceedings{dai2017deep,
  author={Dai, Yu-Yun and Brayton, Robert K.},
  booktitle={2017 IEEE International Symposium on Hardware Oriented Security and Trust (HOST)}, 
  title={Circuit recognition with deep learning}, 
  year={2017},
  volume={},
  number={},
  pages={162-162},
  address={Mclean, VA, USA},
  doi={10.1109/HST.2017.7951826}}

@inproceedings{fayyazi2019deep,
  author={Fayyazi, Arash and Shababi, Soheil and Nuzzo, Pierluigi and Nazarian, Shahin and Pedram, Massoud},
  booktitle={2019 Design, Automation \& Test in Europe Conference \& Exhibition (DATE)}, 
  title={Deep Learning-Based Circuit Recognition Using Sparse Mapping and Level-Dependent Decaying Sum Circuit Representations},
  address={Florence, Italy},
  year={2019},
  volume={},
  number={},
  pages={638-641},
  doi={10.23919/DATE.2019.8715251}}

@inproceedings{chowdhury2021reIGNN,
  author={Chowdhury, Subhajit Dutta and Yang, Kaixin and Nuzzo, Pierluigi},
  booktitle={2021 IEEE/ACM International Conference On Computer Aided Design (ICCAD)}, 
  title={{ReIGNN}: State Register Identification Using Graph Neural Networks for Circuit Reverse Engineering}, 
  year={2021},
  volume={},
  number={},
  pages={1-9},
  address={Munich, Germany},
  doi={10.1109/ICCAD51958.2021.9643498}}

@inproceedings{yasaei2021gnn4ip,
  author={Yasaei, Rozhin and Yu, Shih-Yuan and Naeini, Emad Kasaeyan and Faruque, Mohammad Abdullah Al},
  booktitle={2021 58th ACM/IEEE Design Automation Conference (DAC)}, 
  title={{GNN4IP}: Graph Neural Network for Hardware Intellectual Property Piracy Detection}, 
  year={2021},
  volume={},
  number={},
  pages={217-222},
  address={San Francisco, CA, USA},
  doi={10.1109/DAC18074.2021.9586150}}

@inproceedings{wang2022functionality,
author = {Wang, Ziyi and Bai, Chen and He, Zhuolun and Zhang, Guangliang and Xu, Qiang and Ho, Tsung-Yi and Yu, Bei and Huang, Yu},
title = {Functionality matters in netlist representation learning},
year = {2022},
doi = {10.1145/3489517.3530410},
booktitle = {Proceedings of the 59th ACM/IEEE Design Automation Conference},
pages = {61-66},
numpages = {6},
address = {San Francisco, CA}}

@inproceedings{bucher2022appgnn,
author = {B\"{u}cher, Tim and Alrahis, Lilas and Paim, Guilherme and Bampi, Sergio and Sinanoglu, Ozgur and Amrouch, Hussam},
title = {{AppGNN}: Approximation-Aware Functional Reverse Engineering Using Graph Neural Networks},
year = {2022},
address = {San Diego, California},
doi = {10.1145/3508352.3549471},
booktitle = {Proceedings of the 41st IEEE/ACM International Conference on Computer-Aided Design},
articleno = {152},
pages={1-9}}

@inproceedings{genssler2024HDCircuit,
  author={Genssler, Paul R. and Alrahis, Lilas and Sinanoglu, Ozgur and Amrouch, Hussam},
  booktitle={2024 Design, Automation \& Test in Europe Conference \& Exhibition (DATE)}, 
  title={{HDCircuit}: Brain-Inspired HyperDimensional Computing for Circuit Recognition}, 
  year={2024},
  volume={},
  number={},
  pages={1-2},
  address={Valencia, Spain},
  doi={10.23919/DATE58400.2024.10546587}}

@article{genssler2024CircuitHD,
  author={Genssler, Paul R. and Alrahis, Lilas and Sinanoglu, Ozgur and Amrouch, Hussam},
  journal={IEEE Access}, 
  title={{CircuitHD}: Brain-Inspired Hyperdimensional Computing for Circuit Recognition}, 
  year={2024},
  volume={12},
  number={},
  pages={176280-176290},
  doi={10.1109/ACCESS.2024.3505076}}

@inproceedings{wu2023gamora,
  author={Wu, Nan and Li, Yingjie and Hao, Cong and Dai, Steve and Yu, Cunxi and Xie, Yuan},
  booktitle={2023 60th ACM/IEEE Design Automation Conference (DAC)}, 
  title={Gamora: Graph Learning based Symbolic Reasoning for Large-Scale Boolean Networks}, 
  year={2023},
  volume={},
  number={},
  pages={1-6},
  address={San Francisco, CA, USA},
  doi={10.1109/DAC56929.2023.10247828}}

@inproceedings{chowdhury2023converts,
  author={Chowdhury, Animesh B. and Bhandari, Jitendra and Collini, Luca and Karri, Ramesh and Tan, Benjamin and Garg, Siddharth},
  booktitle={2023 ACM/IEEE 5th Workshop on Machine Learning for CAD (MLCAD)}, 
  title={{ConVERTS}: Contrastively Learning Structurally InVariant Netlist Representations}, 
  year={2023},
  volume={},
  number={},
  pages={1-6},
  address={Snowbird, UT, USA},
  doi={10.1109/MLCAD58807.2023.10299862}}

@misc{opencores,
  author       = {{Oliscience BV}},
  year = {2019-2025},
  title        = {OpenCores: Community for open-source digital designs},
  howpublished = {\url{https://opencores.org/}}}

@misc{freecores,
  author       = {{Tim Ansell}},
  year = {2014-2023},
  title        = {FreeCores: A home for open source hardware cores},
  howpublished = {\url{https://github.com/freecores}}}

@misc{efabless,
  author       = {{Mohamed Kassem}},
  year = {2014-2023},
  title        = {Efabless},
  howpublished = {\url{https://github.com/efabless}}}

@inproceedings{iscas89,
  author={Brglez, F. and Bryan, D. and Kozminski, K.},
  booktitle={1989 IEEE International Symposium on Circuits and Systems (ISCAS)}, 
  title={Combinational profiles of sequential benchmark circuits}, 
  year={1989},
  volume={3},
  number={},
  pages={1929-1934},
  address={Portland, OR, USA},
  doi={10.1109/ISCAS.1989.100747}}

@article{asap7,
title = {ASAP7: A 7-nm finFET predictive process design kit},
journal = {Microelectronics Journal},
volume = {53},
pages = {105-115},
year = {2016},
issn = {1879-2391},
doi = {https://doi.org/10.1016/j.mejo.2016.04.006},
author = {Lawrence T. Clark and Vinay Vashishtha and Lucian Shifren and Aditya Gujja and Saurabh Sinha and Brian Cline and Chandarasekaran Ramamurthy and Greg Yeric}}

@misc{fsed,
    author = {Will Roberts},
    year = {2019},
    title = {fsed - Aho-Corasick string replacement utility},
    url = {https://github.com/wroberts/fsed}
}

@article{ahocorasick1975,
author = {Aho, Alfred V. and Corasick, Margaret J.},
title = {Efficient string matching: an aid to bibliographic search},
issue_date = {June 1975},
publisher = {Association for Computing Machinery},
address = {New York, NY, USA},
volume = {18},
number = {6},
year = {1975},
doi = {10.1145/360825.360855},
journal = {Communications of the ACM},
pages = {333-340},
}

@inproceedings{he2021arithmetic,
  author={He, Zhuolun and Wang, Ziyi and Bai, Chen and Yang, Haoyu and Yu, Bei},
  booktitle={2021 IEEE/ACM International Conference On Computer Aided Design (ICCAD)}, 
  title={Graph Learning-Based Arithmetic Block Identification}, 
  year={2021},
  volume={},
  number={},
  pages={1-8},
  address={Munich, Germany},
  doi={10.1109/ICCAD51958.2021.9643581}}

@inproceedings{torrance2009state,
author={Torrance, Randy and James, Dick},
title={The State-of-the-Art in IC Reverse Engineering},
booktitle={Cryptographic Hardware and Embedded Systems - CHES 2009},
year={2009},
publisher={Springer Berlin Heidelberg},
address={Lausanne, Switzerland},
pages={363--381},
isbn={978-3-642-04138-9}}

@inproceedings{hong2021circuit,
  author={Hong, Xuenong and Lin, Tong and Shi, Yiqiong and Gwee, Bah Hwee},
  booktitle={2021 IEEE International Symposium on the Physical and Failure Analysis of Integrated Circuits (IPFA)}, 
  title={{ASIC} Circuit Netlist Recognition Using Graph Neural Network}, 
  year={2021},
  volume={},
  number={},
  address={Singapore},
  pages={1-5},
  doi={10.1109/IPFA53173.2021.9617311}}

@article{azriel2021survey,
  author    = {Azriel, Leonid and Speith, Julian and Albartus, Nils and Ginosar, Ran and Mendelson, Avi and Paar, Christof},
  title     = {A Survey of Algorithmic Methods in IC Reverse Engineering},
  journal   = {Journal of Cryptographic Engineering},
  volume    = {11},
  number    = {},
  pages     = {299--315},
  year      = {2021},
  doi       = {10.1007/s13389-021-00268-5},
  url       = {https://doi.org/10.1007/s13389-021-00268-5}
}

@misc{anonrepo,
author = {{Centre for Hardware Security}},
title  = {\textsc{RESynth} source code and netlist database},
  year   = {2026},
note = {Available from \url{https://github.com/Centre-for-Hardware-Security/resynth}}
}

@article{kanerva2009hdc,
  author       = {Pentti Kanerva},
  title        = {Hyperdimensional Computing: An Introduction to Computing in Distributed
                  Representation with High-Dimensional Random Vectors},
  journal      = {Cogn. Comput.},
  volume       = {1},
  number       = {2},
  pages        = {139--159},
  year         = {2009},
  url          = {https://doi.org/10.1007/s12559-009-9009-8},
}

@article{xu2026survey,
    author = {Xu, Kevin and Franck, Lucas Daudt and Pagliarini, Sam},
    title = {SoK: Long Paper: A Review of {IC} Logical Reverse Engineering Techniques},
    journal = {Transactions on Cryptographic Hardware and Embedded Systems},
    year = {2026},
    number = {3},
    pages = {342-376}
}

@article{kamada1989graph,
author = {Kamada, T. and Kawai, S.},
title = {An algorithm for drawing general undirected graphs},
year = {1989},
issue_date = {April 1989},
publisher = {Elsevier North-Holland, Inc.},
address = {USA},
volume = {31},
number = {1},
issn = {0020-0190},
url = {https://doi.org/10.1016/0020-0190(89)90102-6},
doi = {10.1016/0020-0190(89)90102-6},
journal = {Inf. Process. Lett.},
month = apr,
pages = {7-15},
numpages = {9}}

@article{li2025dagnnre,
title = {{DAGNN-RE}: Directed acyclic graph neural network for functional reverse engineering of gate-level netlist},
journal = {Integration},
volume = {102},
pages = {1-18},
year = {2025},
doi = {https://doi.org/10.1016/j.vlsi.2024.102343},
author = {Zongtai Li and Liang Yang and Mian Lou}}

@inproceedings{brunner2019fastrelic,
  author={Brunner, Michaela and Baehr, Johanna and Sigl, Georg},
  booktitle={2019 IEEE International Symposium on Hardware Oriented Security and Trust (HOST)}, 
  title={Improving on State Register Identification in Sequential Hardware Reverse Engineering}, 
  year={2019},
  volume={},
  number={},
  pages={151-160},
  address={McLean, VA, USA},
  doi={10.1109/HST.2019.8740844}}

@inproceedings{tashjian2015control,
  author={Tashjian, Edward and Davoodi, Azadeh},
  booktitle={2015 52nd ACM/EDAC/IEEE Design Automation Conference (DAC)}, 
  title={On using control signals for word-level identification in a gate-level netlist}, 
  year={2015},
  volume={},
  number={},
  pages={1-6},
  address={San Francisco, CA, USA},
  doi={10.1145/2744769.2744878}}

@inproceedings{portillo2019rertl,
title = {{RERTL}: Finite State Transducer Logic Recovery at Register Transfer Level}, 
url = {https://par.nsf.gov/biblio/10166324}, 
DOI = {10.1109/AsianHOST47458.2019.9006699}, 
year = {2019},
journal = {2019 Asian Hardware Oriented Security and Trust Symposium (AsianHOST)}, 
address={Xi'an, China},
pages={1-6},
author = {Portillo, Jason and Meade, Travis and Hacker, John and Zhang, Shaojie and Jin, Yier}}

@article{sisco2023loop,
  author = {Sisco, Zachary D. and Balkind, Jonathan
            and Sherwood, Timothy and Hardekopf, Ben},
  title = {Loop Rerolling for Hardware Decompilation},
  journal = {Proc. ACM Program. Lang.},
  year = {2023},
  volume = {7},
  number = {PLDI},
  month = jun,
  note = {{Art. no.} 123, doi: 10.1145/3591237},
  doi = {10.1145/3591237}
}

@inproceedings{meade2016refsm,
  author={Meade, Travis and Zhang, Shaojie and Jin, Yier},
  booktitle={2016 21st Asia and South Pacific Design Automation Conference (ASP-DAC)}, 
  title={Netlist reverse engineering for high-level functionality reconstruction}, 
  year={2016},
  volume={},
  number={},
  address={Macao, China},
  pages={655-660},
  doi={10.1109/ASPDAC.2016.7428086}}

@misc{gov2025cadencefines,
    author = {{Office of Public Affairs}},
    title = {Cadence Design Systems Agrees to Plead Guilty and Pay Over \$140 Million for Unlawfully Exporting Semiconductor Design Tools to a Restricted PRC Military University},
    year = 2025
}

@inproceedings{hasegawa2016trojan,
  author={Hasegawa, Kento and Oya, Masaru and Yanagisawa, Masao and Togawa, Nozomu},
  booktitle={2016 IEEE 22nd International Symposium on On-Line Testing and Robust System Design (IOLTS)}, 
  title={Hardware Trojans classification for gate-level netlists based on machine learning}, 
  year={2016},
  volume={},
  number={},
  pages={203-206},
  address={Sant Feliu de Guixols, Spain},
  doi={10.1109/IOLTS.2016.7604700}}

@inproceedings{rosenblum2010compiler,
author = {Rosenblum, Nathan E. and Miller, Barton P. and Zhu, Xiaojin},
title = {Extracting compiler provenance from program binaries},
year = {2010},
isbn = {9781450300827},
url = {https://doi.org/10.1145/1806672.1806678},
booktitle = {Proceedings of the 9th ACM SIGPLAN-SIGSOFT Workshop on Program Analysis for Software Tools and Engineering},
pages = {21-28},
address = {Toronto, Ontario, Canada}
}

@inproceedings{rosenblum2011compiler,
author = {Rosenblum, Nathan and Miller, Barton P. and Zhu, Xiaojin},
title = {Recovering the toolchain provenance of binary code},
year = {2011},
isbn = {9781450305624},
url = {https://doi.org/10.1145/2001420.2001433},
booktitle = {Proceedings of the 2011 International Symposium on Software Testing and Analysis},
pages = {100-110},
address = {Toronto, Ontario, Canada},
}

@INPROCEEDINGS{benoit2021binary,
  author={Benoit, Tristan and Marion, Jean-Yves and Bardin, Sébastien},
  booktitle={2021 IEEE International Conference on Software Analysis, Evolution and Reengineering (SANER)}, 
  title={Binary level toolchain provenance identification with graph neural networks}, 
  year={2021},
  volume={},
  number={},
  pages={131-141},
  address={Honolulu, HI, USA},
  doi={10.1109/SANER50967.2021.00021}}

@inproceedings{he2022binprov,
author = {He, Xu and Wang, Shu and Xing, Yunlong and Feng, Pengbin and Wang, Haining and Li, Qi and Chen, Songqing and Sun, Kun},
title = {{BinProv}: Binary Code Provenance Identification without Disassembly},
year = {2022},
isbn = {9781450397049},
url = {https://doi.org/10.1145/3545948.3545956},
booktitle = {Proceedings of the 25th International Symposium on Research in Attacks, Intrusions and Defenses},
pages = {350-363},
address = {Limassol, Cyprus}
}

@article{dullien2004bindiff,
author = {Dullien, Thomas},
year = {2004},
month = {07},
pages = {161-173},
title = {Structural Comparison of Executable Objects},
journal = {DIMVA},
doi = {10.17877/DE290R-2007}
}

@inproceedings{xu2017gemini,
author = {Xu, Xiaojun and Liu, Chang and Feng, Qian and Yin, Heng and Song, Le and Song, Dawn},
title = {Neural Network-based Graph Embedding for Cross-Platform Binary Code Similarity Detection},
year = {2017},
isbn = {9781450349468},
url = {https://doi.org/10.1145/3133956.3134018},
booktitle = {Proceedings of the 2017 ACM SIGSAC Conference on Computer and Communications Security},
pages = {363-376},
numpages = {14},
address = {Dallas, Texas, USA}
}

@ARTICLE{lyda2007entropy,
  author={Lyda, Robert and Hamrock, James},
  journal={IEEE Security \& Privacy}, 
  title={Using Entropy Analysis to Find Encrypted and Packed Malware}, 
  year={2007},
  volume={5},
  number={2},
  pages={40-45},
  doi={10.1109/MSP.2007.48}}

@article{sorokin2011entropy,
author = {Sorokin, Ivan},
title = {Comparing files using structural entropy},
year = {2011},
issue_date = {November  2011},
volume = {7},
number = {4},
url = {https://doi.org/10.1007/s11416-011-0153-9},
journal = {J. Comput. Virol.},
month = nov,
pages = {259-265}
}

@article{perronnin2010power,
author="Perronnin, Florent
and S{\'a}nchez, Jorge
and Mensink, Thomas",
title="Improving the Fisher Kernel for Large-Scale Image Classification",
journal="Computer Vision -- ECCV 2010",
year="2010",
vol={6314},
pages="143--156",
isbn="978-3-642-15561-1"
}
\end{document}